\documentclass[pdflatex,sn-mathphys-num]{sn-jnl}

\usepackage{graphicx}
\usepackage{multirow}
\usepackage{amsmath,amssymb,amsfonts}
\usepackage{amsthm}
\usepackage{mathrsfs}
\usepackage[title]{appendix}
\usepackage{xcolor}
\usepackage{textcomp}
\usepackage{manyfoot}
\usepackage{booktabs}
\usepackage{algorithm}
\usepackage{algorithmicx}
\usepackage{algpseudocode}
\usepackage{listings}
\usepackage{xr-hyper}
\usepackage{etoolbox}

\theoremstyle{thmstyleone}

\theoremstyle{thmstyletwo}

\theoremstyle{thmstylethree}

\begin{document}

\title[Article Title]{Sewer-agnostic AI-enabled urban flood prediction under climate change}

\author[1,2]{\fnm{Ao} \sur{Xu}}
\equalcont{These authors contributed equally to this work.}

\author[1,2]{\fnm{Tsering Namgyal}}
\equalcont{These authors contributed equally to this work.}

\author*[1,2]{\fnm{Lina} \sur{Yuan}}\email{lnyuan@geoai.ecnu.edu.cn}

\author[1,2]{\fnm{Jingjie} \sur{Lu}}

\author[1,2]{\fnm{Ting} \sur{Liu}}

\author[1,2]{\fnm{Zijiang} \sur{Song}}

\author*[1,2]{\fnm{Min} \sur{Liu}}\email{mliu@geo.ecnu.edu.cn}

\affil[1]{\orgdiv{Key Laboratory of Geographic Information Science (Ministry of Education)}, \orgname{East China Normal University}, \orgaddress{\city{Shanghai}, \postcode{200241}, \country{China}}}
\affil[2]{\orgdiv{Key Laboratory of Spatial-temporal Big Data Analysis and Application of Natural Resources in Megacities (Ministry of Natural Resources)}, \orgname{East China Normal University}, \orgaddress{\city{Shanghai}, \postcode{200241}, \country{China}}}

\abstract{Operational urban pluvial-flood prediction remains difficult because three barriers are rarely solved together: hydraulically complex urban terrain, unavailable or non-shareable sewer-network data, and the high computational cost of two-dimensional simulations. Here we address these barriers through a sewer-agnostic, physics-supervised framework for city-scale flood forecasting. First, we reconstruct a 1 m urban surface from GF-7 stereo imagery and convert the visible DSM into a hydraulically effective terrain by restoring road- and river-connected flow pathways while preserving dominant building barriers. This provides a scalable alternative to case-specific manual terrain correction. Second, we replace explicit sewer-network hydraulics with interpretable spatial parameter fields that represent net drainage, infiltration and surface-loss capacity, allowing rain-on-grid modelling to capture the combined effects of blue, green and grey drainage infrastructure under limited pipe-network information. Applied to ten typhoon rainfall events in Shanghai, the hydrodynamic model reproduced observed street-level inundation dynamics with an overall pooled RMSE of 0.052 m. Third, we develop Huayu-Urban, an event-scale CNN--Mamba surrogate trained under physical-model supervision to learn complete rainfall--terrain--inundation responses. On three independent events, Huayu-Urban predicted full-domain hourly water-depth fields with 0--2.5 m RMSEs of 0.028--0.069 m and inference times of 56--65 s per city-scale time step. These results provide a low-data, physically interpretable and rapidly updateable pathway for urban flood forecasting under climate change.}


\maketitle
\clearpage

\par As global warming accelerates, flood hazards from extreme rainfall are increasing \cite{Balaian2024UrbanFormFlooding,sanchezmurillo2026whiplash,wang2025synchronized}, yet engineering-ready flood forecasting models remain lacking. Flooding is among the most recurrent natural hazards worldwide, with large-scale assessments indicating that a substantial fraction of the global population is exposed to inundation depths exceeding 0.15 m in a 100-year event  \cite{Rentschler2022FloodExposurePoverty}. Beyond direct economic losses, recent multi-country evidence further highlights the public-health burden of floods, including increased hospitalization risks \cite{Yang2025HospitalizationFloods}. Meanwhile, urban expansion continues to encroach into flood-prone zones, compounding exposure and concentrating risks in dense settlements \cite{Rentschler2023RapidUrbanGrowthFloodZones,wing2022inequitable}. These trends collectively motivate a shared scientific and governance imperative: urban flood modelling and forecasting systems should provide minute-to-hour operational outputs for emergency response while supporting interpretable scenario-based assessments for planning and risk communication \cite{Guo2021UrbanSurfaceWaterFloodModellingReview,Piadeh2022RealTimeUrbanDrainageFloodForecasting,Bodoque2023ProbabilisticMappingInequitable}.

\par Despite steady advances, an urban rainfall–runoff and inundation forecasting system that can operate routinely at city scale remains difficult to realize. Existing reviews consistently emphasize three fundamental bottlenecks. First, data constraints are systemic: metre-scale topographic products, timely precipitation forcing, and drainage-network information are rarely available in a consistent, up-to-date and shareable manner across cities \cite{Guo2021UrbanSurfaceWaterFloodModellingReview,Piadeh2022RealTimeUrbanDrainageFloodForecasting}. Yet urban flooding is governed by micro-topographic controls—roads, curbs, buildings, local depressions—that strongly modulate conveyance and ponding, making high-fidelity surface representation indispensable for credible predictions \cite{Sanders2017HydrodynamicModelingUrbanFloodFlows,Jiang2022DEMTreatmentUrbanFlood}. Second, computational constraints are substantial: two-dimensional shallow-water simulations on large domains require stringent resources for memory, I/O, and runtime, and real-time operation becomes challenging even with simplified solvers or accelerations \cite{Guo2021UrbanSurfaceWaterFloodModellingReview,Sanders2017HydrodynamicModelingUrbanFloodFlows}. Although fast approximations such as cellular automata have been proposed to improve computational efficiency for pluvial flooding \cite{Ghimire2013Fast2DUrbanPluvialCA}, transferring these methods into operational, observation-validated systems at city scale remains non-trivial. Third, methodological constraints persist: while machine-learning surrogates are increasingly explored, robust generalization across events and cities, explicit uncertainty treatment, and physical consistency remain open issues that directly affect operational trustworthiness \cite{Bodoque2023ProbabilisticMappingInequitable,Bentivoglio2023HydraulicsBasedGNNFlood,Xu2025DeepNeuralOperatorUrbanInundation}.

\par Recent progress in data-driven and hybrid modelling points to potential pathways forward, but also clarifies the remaining gap. Hydraulics-informed graph neural networks have shown promise for rapid spatio-temporal flood simulation by embedding structural constraints into learning-based surrogates \cite{Bentivoglio2023HydraulicsBasedGNNFlood}. Deep neural operators have also been explored to emulate inundation dynamics on spatial–temporal meshes, aiming to improve scalability beyond traditional architectures \cite{Xu2025DeepNeuralOperatorUrbanInundation}. In parallel, high-resolution flood studies have increasingly leveraged remote sensing and crowdsourced observations to enhance data availability and validation density in urban settings \cite{Su2022HighResFloodSimulationRemoteSensingCrowdsourcing}. Nevertheless, the operational deployment of these approaches is often limited by domain shifts, heterogeneous training data, and the difficulty of communicating uncertainty in ways that support equitable risk management—an issue highlighted by recent critiques showing that overlooking probabilistic considerations can yield inequitable flood risk outcomes \cite{Bodoque2023ProbabilisticMappingInequitable,hale2026transformative}.

\par On the forcing side, precipitation prediction itself is undergoing rapid transformation. Deep generative nowcasting of radar echoes has demonstrated skilful short-lead (0–2 h) precipitation forecasts, offering update cycles compatible with emergency operations \cite{Ravuri2021DeepGenerativeNowcasting}. Beyond nowcasting, AI-based medium-range global forecasting systems have reported competitive skill across multiple meteorological variables while reducing computational latency, potentially enabling low-cost scenario generation and ensemble forcing for downstream impact models \cite{Lam2023LearningMediumRangeForecasting,Bi2023AccurateMediumRange3DNN}. However, translating rainfall forecast skill into actionable inundation forecasts remains challenging because urban flood response is highly nonlinear and sensitive to local topography and parameterization, such that small forcing errors may amplify into large discrepancies in predicted depths, extents, and recession times \cite{Guo2021UrbanSurfaceWaterFloodModellingReview,Sanders2017HydrodynamicModelingUrbanFloodFlows,Jiang2022DEMTreatmentUrbanFlood}.

\par A particularly persistent barrier to city-scale applicability is the availability and usability of topographic data. Most globally accessible public DEM products remain at 10–30 m resolution, whereas credible urban inundation modelling often requires grid resolutions finer than ~5 m to represent micro-topographic controls on flow pathways and ponding \cite{Guo2021UrbanSurfaceWaterFloodModellingReview,Sanders2017HydrodynamicModelingUrbanFloodFlows}. Moreover, DEM preprocessing choices—especially building treatment—can introduce systematic errors that propagate into inundation estimates, affecting both simulated depths and extents \cite{Jiang2022DEMTreatmentUrbanFlood,schubert2012building}. Practical workflows therefore increasingly combine multi-source data (e.g., remote sensing plus local or crowdsourced observations) to reach higher effective resolution and improve realism, yet such approaches still face variability in data quality and transferability across cities \cite{Su2022HighResFloodSimulationRemoteSensingCrowdsourcing}. In summary, metre-scale surface representation is widely recognized as a prerequisite for operationally relevant urban flood forecasting, but achieving it consistently at large spatial extents remains a core challenge \cite{Guo2021UrbanSurfaceWaterFloodModellingReview,Sanders2017HydrodynamicModelingUrbanFloodFlows,Jiang2022DEMTreatmentUrbanFlood,Su2022HighResFloodSimulationRemoteSensingCrowdsourcing}.

\par In addition to surface representation, drainage infrastructure data scarcity is a major impediment to routine deployment. Many promising pipelines assume detailed sewer network geometries and hydraulic parameters, but such datasets are often inaccessible, outdated, or non-shareable due to fragmented governance and security concerns. As a result, sewer-agnostic strategies have been explored to approximate drainage effects. For example, drainage capacity has been approximated in 2D models using DEM-based depression filling to emulate sewer removal of surface water, providing a pragmatic workaround when networks are unavailable \cite{Li2023ApproximationSewerDrainageEffect}. Other studies have attempted to quantify drainage losses associated with road facilities by combining drainage-effect assessment models with street-view imagery, enabling data-driven estimation of localized drainage behaviour \cite{Xing2022DrainageLossStreetView}. While valuable, these strategies typically involve strong data dependencies, limited validation, or uncertain generalization to extreme events and to cities with different infrastructure configurations \cite{Li2023ApproximationSewerDrainageEffect,Xing2022DrainageLossStreetView}.

\par Finally, it is instructive to contrast progress in adjacent domains. In riverine settings, large-scale prediction of extreme floods in ungauged watersheds has been advanced using recurrent neural networks trained on public discharge data, demonstrating that data-driven forecasting can be reliable under severe observational constraints \cite{Nearing2024GlobalPredictionExtremeFloods}. In urban settings, deep-learning-based nowcasting of inundation has been explored using radar rainfall as input (e.g., U-RNN), highlighting the potential for rapid prediction under operational time constraints \cite{Cao2025URNNUrbanFloodNowcasting}. Machine-learning approaches have also been used for rapid urban inundation prediction via rainfall pattern recognition, offering fast approximations but typically requiring careful calibration and rigorous assessment of robustness across event types \cite{Chen2024UrbanInundationRapidPredictionMLRainPattern}. Collectively, these developments suggest that the next step is not merely to improve predictive accuracy in a single case study, but to establish a deployable, city-scale framework that reconciles (i) high-resolution surface representation, (ii) infrastructure-data scarcity, (iii) observational credibility, and (iv) operational latency and lead time requirements \cite{Guo2021UrbanSurfaceWaterFloodModellingReview,Piadeh2022RealTimeUrbanDrainageFloodForecasting,Bodoque2023ProbabilisticMappingInequitable,Sanders2017HydrodynamicModelingUrbanFloodFlows,Jiang2022DEMTreatmentUrbanFlood,Su2022HighResFloodSimulationRemoteSensingCrowdsourcing,Cao2025URNNUrbanFloodNowcasting,Chen2024UrbanInundationRapidPredictionMLRainPattern,Li2023ApproximationSewerDrainageEffect,Xing2022DrainageLossStreetView} . 
\par To address these challenges, we develop a sewer-agnostic, city-scale urban flood forecasting framework that combines metre-scale satellite-derived terrain conditioning, spatially parameterized surface losses, observation-constrained hydrodynamic simulation, and a recurrent deep-learning surrogate to enable rapid inundation prediction under limited drainage-network information.

\section{Metre-scale terrain reconstruction and hydraulic conditioning}
\par Accurate representation of urban micro-topography is essential for physically meaningful pluvial flood modelling \cite{Wang2018UrbanFeatures,Geng2024Microtopography}. In dense urban environments, shallow overland flow is shaped not only by broad terrain gradients but also by metre-scale surface features. These include roads, embankments, riverbanks, elevated transport corridors and building footprints \cite{Leitao2016UrbanDEM}. Such features determine whether rainfall runoff is conveyed, obstructed or temporarily stored. However, raw satellite-derived DSMs capture the visible urban surface rather than the hydraulically effective terrain required for two-dimensional flood simulation. Artefacts from stereo-matching errors, reflective water surfaces, vegetation, elevated structures and fragmented ground extraction can therefore introduce artificial barriers, disconnect drainage pathways and distort simulated inundation patterns \cite{Xing2022DEMCorrection}.

\par Existing urban flood studies often address these issues through case-specific terrain editing, such as channel carving, road smoothing and local barrier correction \cite{Noh2018HyperResolution}. Although effective in individual applications, such interventions are costly, difficult to standardize and poorly suited to rapidly changing urban environments. This limitation is critical for scalable city-scale flood prediction, where terrain inputs must be updated as new satellite imagery, land-cover data or infrastructure information become available. We therefore developed a semi-automated terrain reconstruction and hydraulic conditioning workflow. This workflow converts a metre-scale satellite DSM into a hydraulically consistent surface for rainfall-driven overland-flow routing. Rather than seeking survey-grade absolute elevations everywhere, it recovers a relative hydraulic surface that preserves realistic gradients, conveyance pathways, storage depressions and dominant urban flow barriers.

\par We first generated a 1 m DSM from GF-7 stereo imagery using the stereo reconstruction workflow described in Methods. The raw DSM was then converted into a hydraulically conditioned urban terrain through three procedures: vector-constrained conditioning of road and river corridors, slope-based DTM filtering and preservation of dominant urban barriers. Detailed procedures are provided in the “DSM reconstruction and hydraulic conditioning” section of Methods. Stripe artefacts and isolated elevation spikes were removed. Fragmented ground pixels in dense built-up areas were also reconnected to produce a continuous hydraulic base surface. Buildings were then retained or reintroduced using footprint and height information, preserving their role as major obstructions to overland flow.

\par Hydraulic connectivity was enforced using road and water-network vectors. Long roads and river reaches were first divided into local processing segments to avoid excessive smoothing across internally heterogeneous features. Within each road segment, a local lower-envelope elevation statistic was used to approximate the hydraulically effective ground-level flow corridor. This reduced artificial road barriers caused by elevated structures, vehicles, vegetation and stereo artefacts. Within each river segment, the median DSM elevation was used to suppress extreme water-surface matching outliers caused by specular reflection and weak texture. Water polygons and buffered river corridors were then integrated to form a continuous drainage skeleton. The detailed implementation steps and rationale for the road- and water-network conditioning are described in Supplementary Sections~S2.3.

\par Where road and river masks overlapped, river corridors were given precedence. This choice maintained drainage-network continuity, which is more consequential for rainfall-driven flood routing than preserving local road-surface smoothness at bridge crossings. Remaining artificial depressions were corrected using a constrained filling procedure, improving flow connectivity without removing plausible local storage. The resulting conditioned terrain provided the geometric basis for subsequent rain-on-grid hydrodynamic simulations.

\par
\begin{figure}[htbp]
    \centering
    \includegraphics[width=\textwidth]{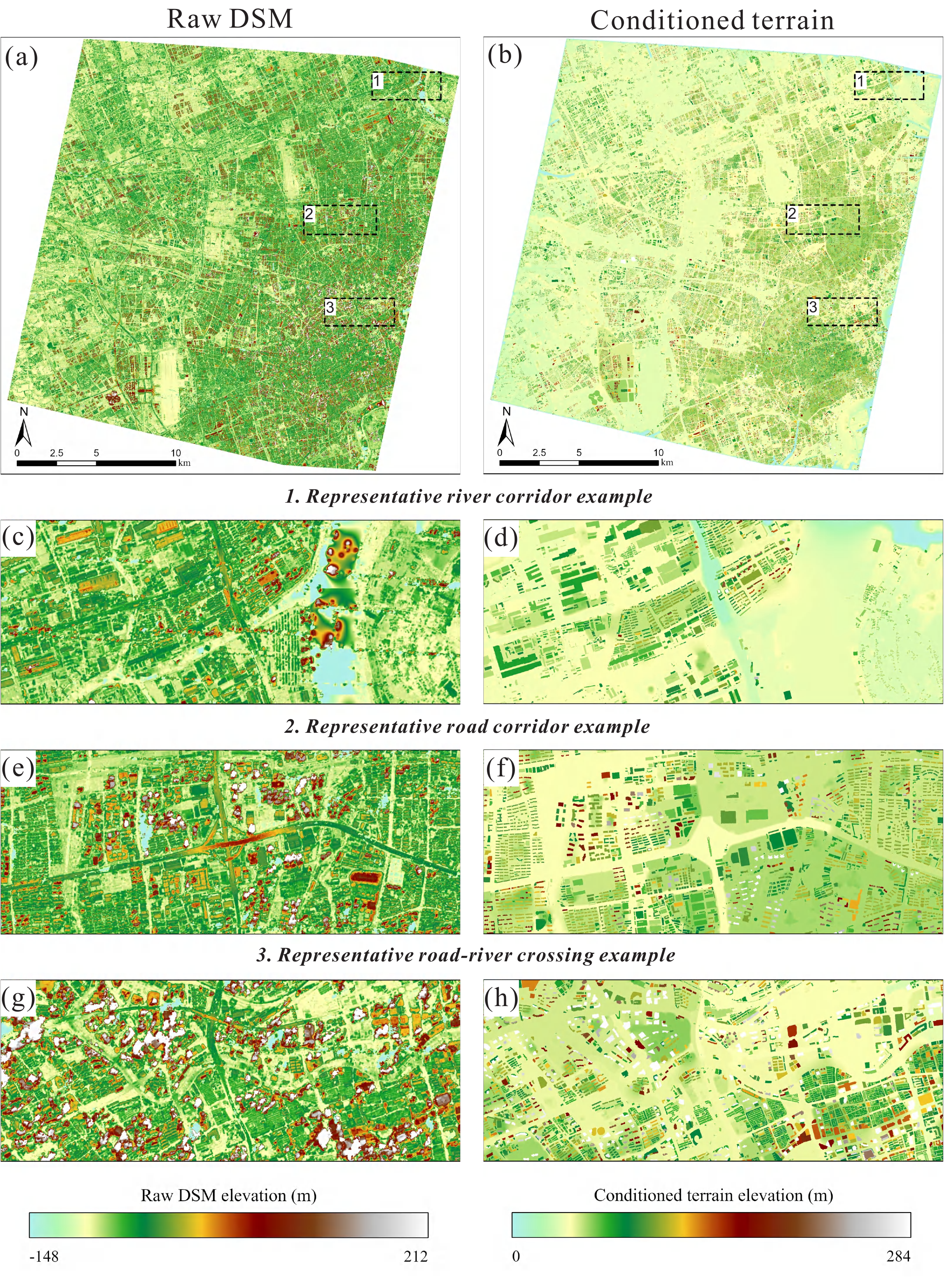}
    \caption{
    \textbf{Comparison of the raw stereo DSM and the hydraulically conditioned terrain.}
    Full-domain maps and representative local examples are shown for a river corridor, a road corridor and a road--river crossing. Hydraulic conditioning suppresses water-surface artefacts, reduces spurious road-surface roughness and preserves drainage continuity at road--river overlaps. Independent elevation colour scales are used for visual readability.
    }
    \label{fig:tc}
\end{figure}

 Fig.~\ref{fig:tc} shows the full-domain hydraulically conditioned terrain. The result indicates that metre-scale surface continuity and major urban topographic controls were preserved after conditioning. Representative local three-dimensional examples in Supplementary Fig.~S1 further illustrate the suppression of raw-DSM artefacts, the reconnection of hydraulically meaningful flow pathways and the retention of major urban barriers.

\section{Sewer-agnostic rain-on-grid hydrodynamic modelling with parsimonious parameter fields}
\par Detailed sewer-network data are often unavailable, non-shareable or rapidly outdated in megacities. Urban drainage performance is also governed by a coupled system that extends beyond pipes, including pumps and gates, open channels, distributed storage and infiltration, and green-blue-grey infrastructure \cite{Alves2019GBG,garridobaserba2024decentralization}. To enable city-scale modelling under these constraints, we adopted a sewer-agnostic strategy. This strategy represents net drainage and loss capacity through spatially distributed, interpretable parameter fields rather than explicit 1D sewer hydraulics. It also accounts for spatial heterogeneity in urban form beyond total impervious extent \cite{Zhu2025UrbanMorphologyPluvialFlooding}.

\par Parameter fields were derived from Dynamic World 10 m land cover and post-processed to address a common urban modelling failure mode. The original built class merges roads and buildings, which can spuriously assign non-zero infiltration to buildings. This may produce unrealistic “water leaking from buildings” and wall-adjacent artefacts in dense urban scenes. We therefore used independent building footprints and road vectors to reclassify built pixels into building and road classes. Distinct parameter priors were then assigned to each class. This correction preserves the intended hydrological contrast between near-impervious transport corridors and effectively non-infiltrating building blocks, while retaining the scalability of a global land-cover product.

\par Rainfall-driven surface inundation was simulated using HEC-RAS v6.6 in a pure 2D Rain-on-Grid configuration, without sewer-network data or 1D drainage coupling. A total of ten observed typhoon rainfall events were used as event-specific rainfall forcing for the hydrodynamic simulations. Detailed information on the typhoon-related rainfall events is provided in Supplementary Table~S4. Although Bebinca and Pulasan were two separate typhoon events, they were treated as one compound rainfall event in the simulations because their rainfall forcing and inundation response were temporally connected. The 2D mesh contained 1,478,300 cells. No breaklines were included. We used a 1-min computation interval and exported hydrograph, mapping and detailed outputs at 1-h intervals. Spatially variable rainfall forcing was constructed from 1-h rain-gauge observations using Thiessen polygon partitioning. Each polygon was assigned the corresponding gauge time series.

\par
\begin{figure}[H]
    \centering
    \includegraphics[width=\textwidth]{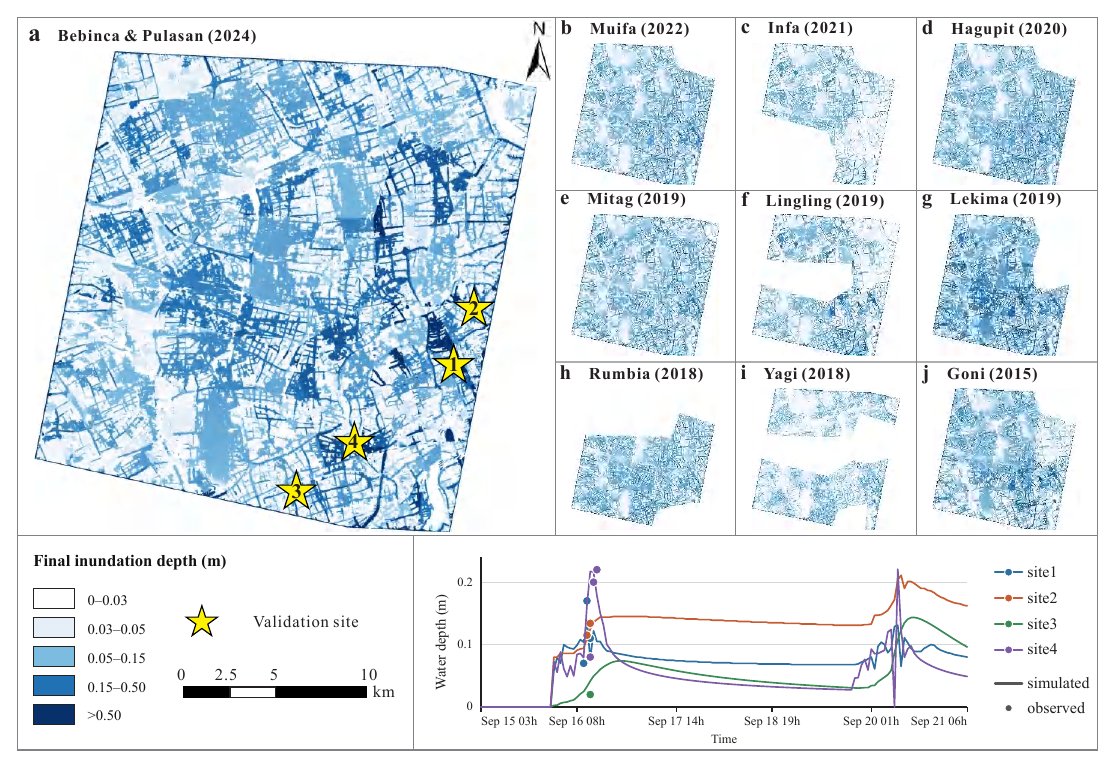}
    \caption{
    \textbf{Event-based inundation simulations and site-level validation.} Final inundation depth maps are shown for ten typhoon rainfall events, with panel \textbf{a} showing Bebinca--Pulasan (2024) and panels \textbf{b--j} showing the other historical events. The site-level validation was conducted for the Bebinca--Pulasan event, for which simulated water depths were compared with observed water-depth records at four street-intersection sites. The yellow stars indicate the observation sites used for calibration and validation. Site 1 is located at the Jiangxi Middle Road--Beijing East Road intersection, Site 2 at the Xiangyanqiao Road--Linping North Road intersection, Site 3 at the Tianlin Road--Hongcao Road intersection, and Site 4 at the Zhongshan West Road--Hongqiao Road intersection. The bottom-right inset compares simulated and observed water-depth time series at the four validation sites during the Bebinca--Pulasan event.
    }
    \label{fig:hec_depth_validation}
\end{figure}

 Infiltration losses were represented using the Deficit \& Constant scheme. This scheme parameterizes the initial moisture deficit and the constant infiltration or percolation capacity after the deficit is filled. It therefore provides a compact and physically interpretable control on losses under intense rainfall. Spatial parameter rasters included surface roughness and loss-related fields, such as Manning’s n, percent impervious, maximum and initial deficit, and constant rate. Detailed infiltration-loss parameter values are reported in Supplementary Table~S5. To limit calibration freedom, we adjusted only a minimal set of class-level scaling factors rather than fitting parameters pixel by pixel. Parameters were calibrated against three observed inundation-depth records at the Jiangxi Middle Road–Beijing East Road intersection during the Bebinca–Pulasan event, resulting in a calibration RMSE of 0.033 m.The calibrated model was then assessed using the remaining observations from three additional intersections. Across all nine matched calibration and validation records, the overall pooled RMSE was 0.052 m. Site-specific RMSEs, observation counts, and the calibration/validation roles of each intersection are reported in Table S1. A supplementary temporal-shift sensitivity analysis was also conducted for the Tianlin Road--Hongcao Road and Zhongshan West Road--Hongqiao Road validation sites, where apparent timing offsets were observed. Delaying the simulated water-depth series by 2--3 h reduced the pooled RMSE for these two sites from 0.073 m to 0.019 m, indicating that part of the mismatch may be related to rainfall-forcing timing uncertainty rather than water-depth magnitude errors alone (Supplementary Table S2). Nevertheless, the original time-matched RMSEs were retained as the primary validation statistics. We also compiled geolocated social-media posts and news reports as opportunistic flood observations to examine whether the simulated inundation hotspots were spatially consistent with reported flooding locations. This design preserves interpretability and transferability while allowing the model to match event-scale observations under infrastructure data scarcity. Figure~\ref{fig:hec_depth_validation} summarizes the spatial inundation patterns across ten typhoon rainfall
events and evaluates the temporal water-depth dynamics at four street-intersection
observation sites. The simulated inundation evolution processes for the ten typhoon events are shown in Supplementary Figs.~S2--S11.

\section{Huayu-Urban: Deep-learning model for rapid flood prediction}

\par We formulated urban pluvial flooding as a time-evolving hydrodynamic response of heterogeneous urban surfaces to rainfall forcing \citep{Bates2022, Teng2017, Costabile2021}. In the process-based simulations, rainfall is converted into surface runoff, local storage and two-dimensional overland flow under the constraints of terrain, infiltration capacity and spatially variable land-surface properties. Flood evolution is therefore not treated as a static input--output mapping, but as a coupled spatiotemporal process governed by topographic gradients, impervious surfaces, hydraulic connectivity and local depressions. Although such physics-based models provide physically interpretable flood dynamics, their computational cost increases rapidly with domain size, spatial resolution, event duration and the number of rainfall scenarios, limiting their direct use for rapid forecasting and repeated scenario analysis \citep{Ivanov2021, Ming2020, Fraehr2023}.

\par To overcome this limitation, we developed a deep-learning surrogate model to approximate the spatiotemporal response of the hydrodynamic model at substantially lower computational cost \citep{Zahura2020, Fraehr2023, Fraehr2024,lee2024physicsinformed,hacesgarcia2025surrogates}. The surrogate takes rainfall sequences, terrain and parameterized land-surface attributes as inputs, and learns to reproduce the hourly water-depth fields generated by the process-based model. Rather than replacing the hydrodynamic model, the surrogate serves as a response emulator trained under physical-model supervision, preserving the dominant spatial controls and temporal dependencies embedded in the simulated flood fields.

\begin{figure}[htbp]
    \centering
    \includegraphics[width=\textwidth]{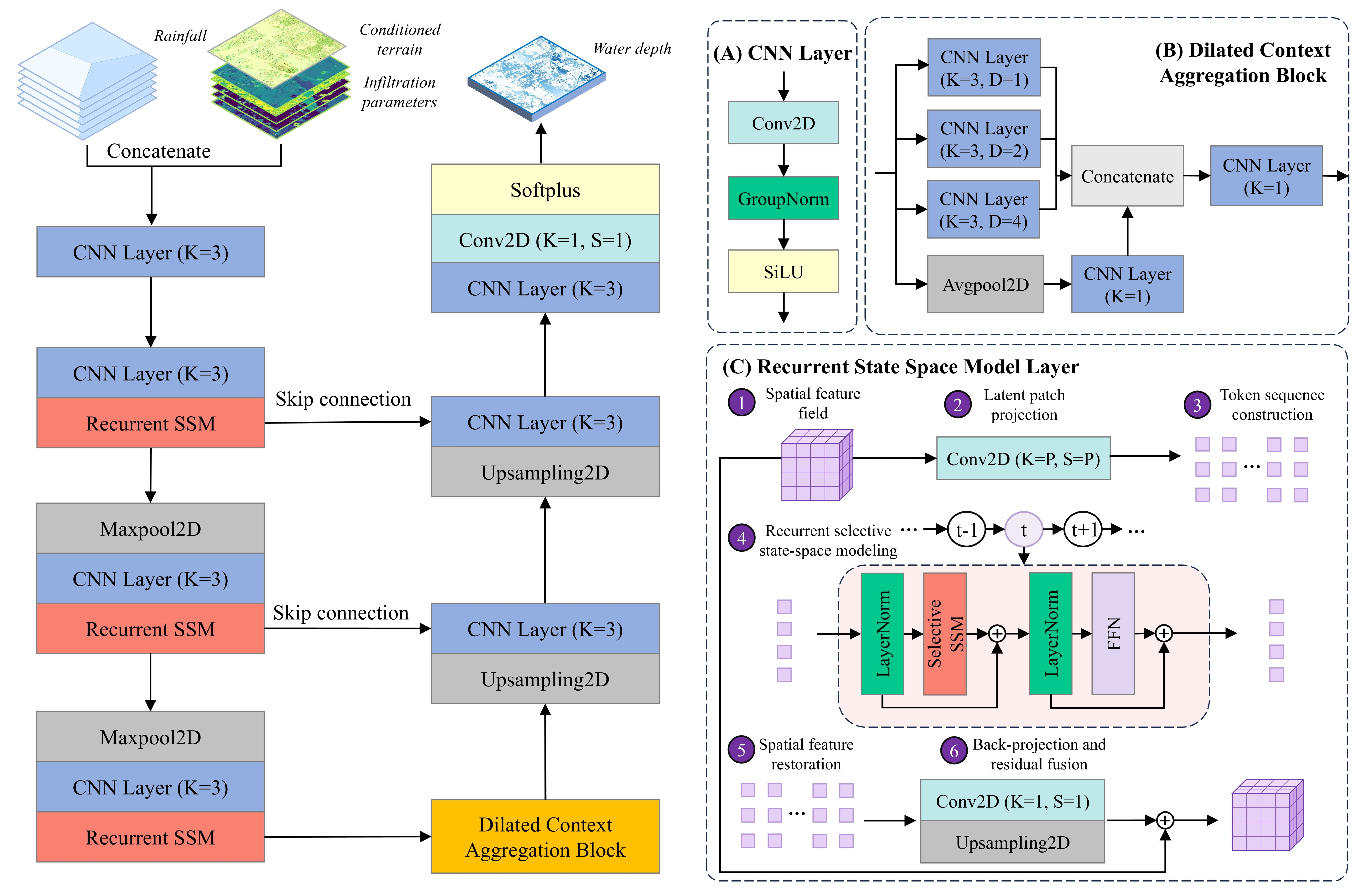}
    \caption{Architecture of the Huayu-urban model.The Huayu-urban model is designed for event-based urban inundation prediction using rainfall forcing, hydraulically conditioned terrain and spatially distributed infiltration parameters as inputs, and gridded water depth as output. Dynamic rainfall fields and static urban-surface descriptors are concatenated and encoded by convolutional layers. The encoder progressively extracts multi-scale spatial representations through convolution and max-pooling, while recurrent state-space model layers propagate event-level temporal information. Skip connections transfer hierarchical spatial features to the decoder, where upsampling and convolutional layers restore the original grid resolution. A final prediction head with Softplus activation constrains the simulated water depth to be non-negative.
\textbf{(A)} Basic convolutional layer composed of two-dimensional convolution, group normalization and SiLU activation.
\textbf{(B)} Dilated context aggregation block, which integrates parallel convolutional branches with different dilation rates and pooled contextual features to enhance multi-scale spatial representation.
\textbf{(C)} Recurrent state-space model layer, where spatial feature fields are projected into latent patch tokens, organized as temporal-spatial token sequences, updated by selective recurrent state-space modelling, and projected back to the spatial domain through back-projection and residual fusion.
Here, $K$, $D$, $S$ and $P$ denote kernel size, dilation rate, stride and patch size, respectively.}
    \label{fig:huayu-urban}
\end{figure}

\par Rather than being trained on short and isolated temporal fragments, the surrogate was trained at the scale of complete flood events, with sequence lengths ranging from approximately two days to one week. This event-based strategy allows the model to learn the pattern of flooding over full rainfall episodes, and thus better reflects the temporal structure of real urban inundation processes.

\par The network combines convolutional feature encoding, recurrent state-space modelling and multi-scale context aggregation. Convolutional layers first encode local terrain structure, infiltration-related properties and rainfall forcing into spatial feature fields, allowing the model to identify flood-prone depressions, flow pathways and land-surface heterogeneity. A hierarchical encoder--decoder structure enlarges the effective receptive field while retaining fine-scale spatial detail through skip connections \citep{Ronneberger2015}. To represent event-scale temporal dependence, recurrent state-space layers propagate latent states through the rainfall sequence, enabling the model to account for hydrological memory associated with antecedent rainfall, cumulative storage and evolving surface-water connectivity \citep{Gu2023}. A dilated context aggregation block further integrates multi-scale spatial information, improving the representation of cross-neighbourhood flow interactions and broader contributing areas without excessive computational overhead \citep{Yu2016}. The final regression head produces non-negative water-depth estimates for each output time step.

\par Once trained, the surrogate can rapidly generate event-scale flood-depth sequences from rainfall inputs and fixed surface parameters. When coupled with updated meteorological forecasts, the same framework can support rolling prediction of future inundation extent and water depth \citep{Najafi2024, Bao2025}. Compared with repeated full hydrodynamic simulations, the surrogate provides a computationally efficient pathway for rapid flood forecasting, scenario screening and large-area urban risk assessment, while retaining a physically informed connection to the underlying process model.The predicted inundation evolution processes for the three independent test events are shown in Supplementary Figs.~S12--S14.
\begin{table}[t]
\centering
\footnotesize
\setlength{\tabcolsep}{2.8pt}
\renewcommand{\arraystretch}{1.12}
\caption{\textbf{Event-level prediction accuracy and computational efficiency for independent test events.}}
\label{tab:pred_error}

\begin{tabular*}{\textwidth}{@{\extracolsep{\fill}}lccccccc@{}}
\toprule
Event & $T$ & \multicolumn{2}{c}{0--2.5 m} & \multicolumn{2}{c}{All valid pixels} & Cov. & $t_{\mathrm{step}}$ \\
\cmidrule(lr){3-4}
\cmidrule(lr){5-6}
 & (h) & RMSE & MAE & RMSE & MAE & (\%) & (s) \\
\midrule
Bebinca--Pulasan & 148 & 0.069 & 0.023 & 0.155 & 0.027 & 99.89 & 64.98 \\
Muifa            & 48  & 0.029 & 0.009 & 0.029 & 0.009 & 100.00 & 56.48 \\
Rumbia           & 42  & 0.028 & 0.007 & 0.039 & 0.007 & 99.99 & 58.25 \\
\bottomrule
\end{tabular*}

\vspace{2pt}
\footnotesize
$T$ denotes event duration. RMSE and MAE are reported in metres. 
Cov. denotes valid-pixel coverage. 
$t_{\mathrm{step}}$ denotes the average inference time per full-domain time step.
\end{table}

\begin{figure}[htbp]
    \centering
    \includegraphics[width=\textwidth]{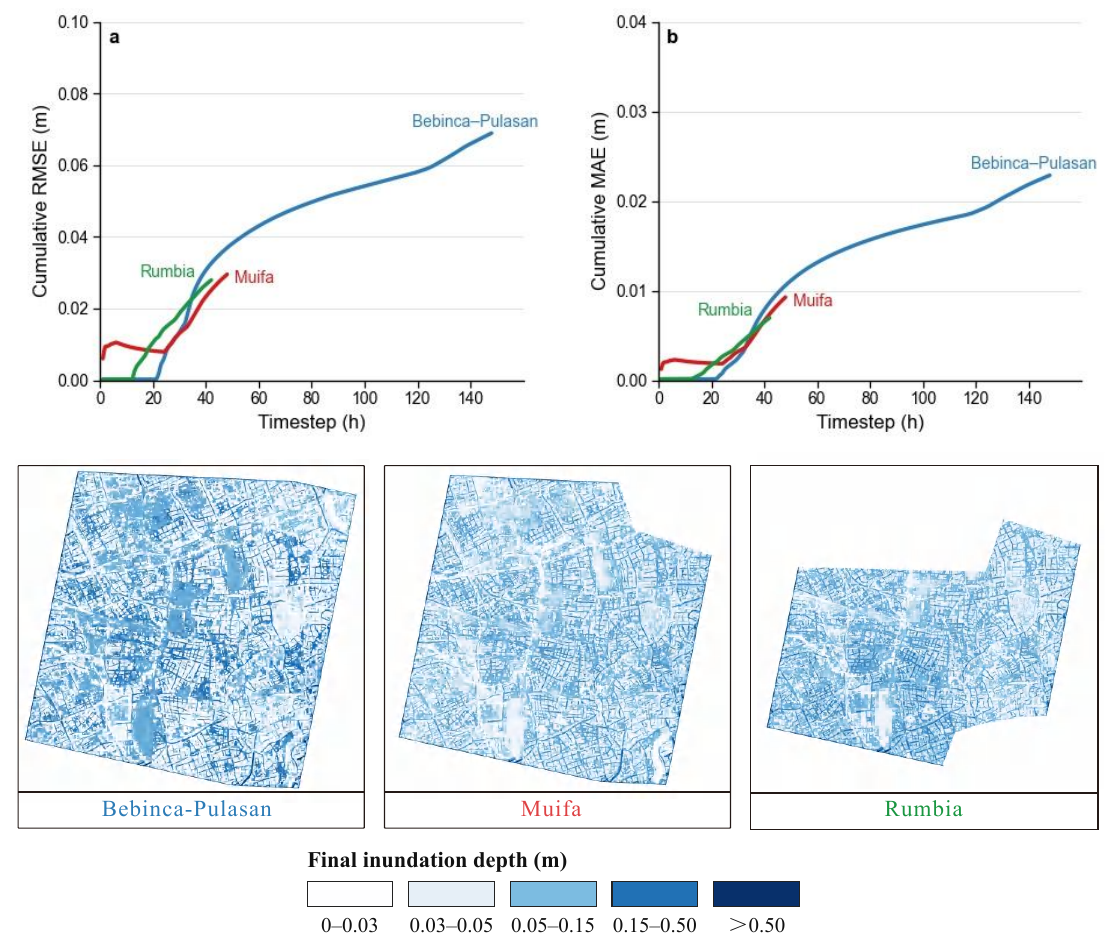}
    \caption{
    \textbf{Prediction performance for three independent flood events.}
    The upper panels show the cumulative RMSE (0–2.5) and MAE of predicted inundation depth over time for the Bebinca--Pulasan, Muifa, and Rumbia events. The lower panels present the corresponding final predicted inundation-depth maps. The color scale denotes final inundation depth in metres.
    }
    \label{fig:pred}
\end{figure}

\section{Methods}
\subsection{Study area}
\par
\begin{figure}[t]
  \centering
  \includegraphics[width=\linewidth]{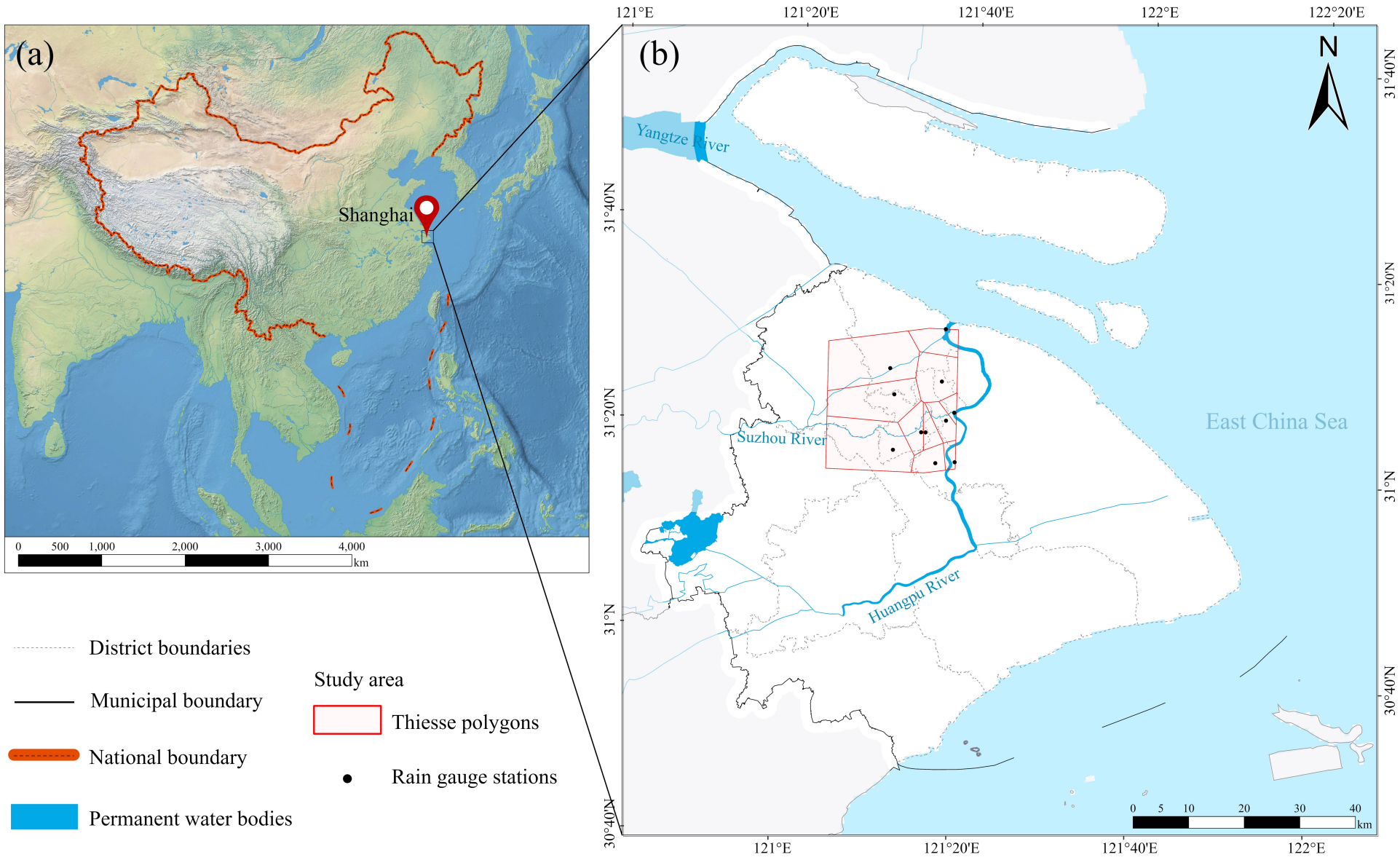}
  \caption{Study area and spatial partitioning of rainfall forcing. (a) Location of Shanghai on the eastern coast of China. As a low-lying coastal megacity situated at the Yangtze River estuary and exposed to typhoon-induced heavy rainfall, Shanghai is highly susceptible to pluvial flooding. (b) Study area in central Shanghai, showing the municipal boundary, district boundaries, major rivers, rain gauge stations and Thiessen polygons used to distribute rainfall forcing in the hydrodynamic simulations.}
  \label{fig:studyarea}
\end{figure}

 The study area covers the central urban area of Shanghai and the adjacent northern riverfront corridor (Fig.~\ref{fig:studyarea}). Located at the confluence of the Huangpu River and Suzhou Creek, the domain contains dense high-rise developments and major transportation corridors concentrated along the waterfronts. The terrain is predominantly low-lying and gently sloping, consistent with the geomorphic setting of the Yangtze River Delta alluvial plain.

\par As a low-lying coastal megacity at the Yangtze River estuary, Shanghai is frequently affected by typhoon-induced extreme rainfall, which can trigger severe pluvial flooding. In this domain, the high proportion of impervious surfaces, complex drainage conditions, and strong concentration of population and assets further amplify flood risk and the potential for substantial losses during intense rainstorms. Consistent with this high-risk setting, the Coastal City Flood Vulnerability Index identified Shanghai as the most vulnerable among the major coastal cities assessed, and future climate change is expected to further intensify flood exposure in the city \cite{Balica2012FloodVulnerabilityIndexCoastalCities}.

\subsection{Data}
\par Multiple datasets were used to support terrain reconstruction, hydraulic conditioning, rainfall forcing and surface parameterization. GF-7 stereo imagery acquired on 23 March 2022, including a 0.6 m forward-view image and a 0.8 m backward-view image, was used to generate the initial 1 m DSM through stereo matching and forward intersection. Citywide vector datasets, including water bodies, river networks, roads and building footprints, were used to impose hydraulic consistency and characterize key urban surface features. Water bodies were represented as polygons, while river polylines were buffered according to stream order and then merged with the water-body polygons to construct a continuous drainage network. Road and building layers were used to refine surface conveyance and restore major urban flow barriers.

\par Historical rain-gauge station locations and rainfall time series were obtained from the Shanghai flood-control information platform. Land cover was derived from Dynamic World 10 m land-cover data using the 2025 \texttt{label\_mode} product. To better represent dense urban surfaces, the original ``built'' class was further refined into building and road categories using the independent building-footprint and road-vector datasets. Supplementary Table ~S3 summarizes the content, sources, formats and quantities of all datasets used in this study. All datasets were subjected to preprocessing and quality control, and were harmonized to the Shanghai 2000 projected coordinate system and the Wusong vertical datum.

\subsection{Modelling framework}
\par
\begin{figure}[t]
  \centering
  \includegraphics[width=\linewidth]{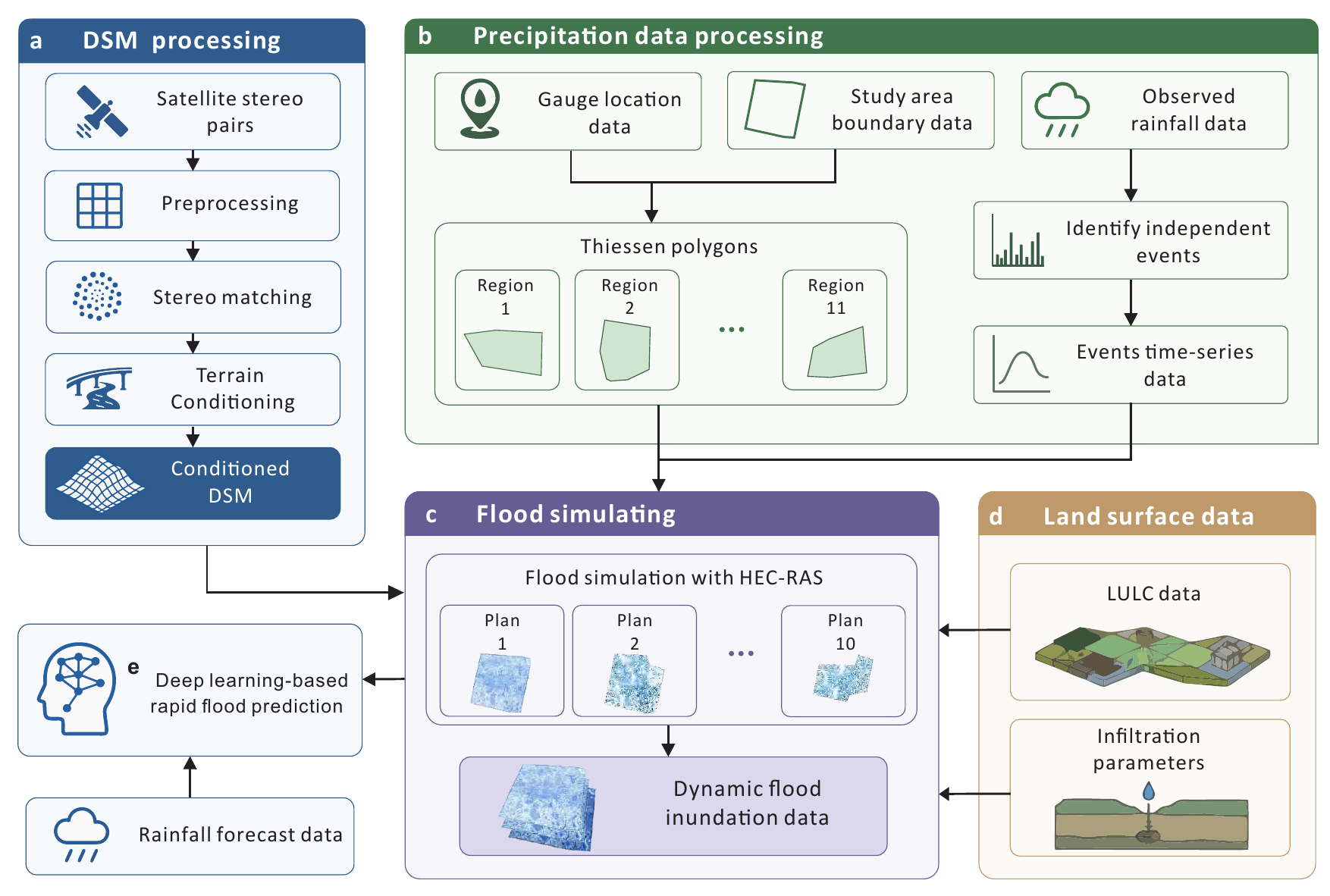}
  \caption{Overall modelling framework of the proposed urban pluvial-flood prediction system. The framework consists of metre-scale terrain reconstruction and hydraulic conditioning, sewer-agnostic rain-on-grid hydrodynamic simulation, surrogate-model training, and rolling operational forecasting. Physics-based simulations provide both event hindcasts and training targets for the deep-learning surrogate, which enables rapid generation of city-scale flood products.}
  \label{fig:framework}
\end{figure}

 Overall workflow. We implemented a two-model framework in which a physics-based hydrodynamic model provides an observation-anchored reference for event hindcasting and for generating training targets, while a deep-learning surrogate enables rapid inference for operational products under stringent latency constraints.The overall modelling framework is shown in Fig.~\ref{fig:framework}.

\par Physics-based model (HEC-RAS 2D Rain-on-Grid). We modelled rainfall-driven urban inundation using HEC-RAS v6.6 in a pure 2D Rain-on-Grid configuration, without sewer-network data or 1D drainage coupling. The 2D mesh contains 1,478,300 cells (average face length 20 m) and does not include breaklines. We used a 1-min computation interval and wrote hydrograph, mapping and detailed outputs at 1-h intervals. Spatially variable rainfall forcing was derived from 1-h rain-gauge observations using Thiessen polygon partitioning, assigning each polygon the corresponding gauge time series. Infiltration losses were represented using the Deficit\&Constant scheme. Model parameters were calibrated against observed inundation depths at Jiangxi Middle Road--Beijing East Road and validated using independent observations from Xiangyanqiao Road--Linping North Road, Tianlin Road--Hongcao Road, and Zhongshan West Road--Hongqiao Road. Further details are provided in Supplementary Table~S1.

\subsection{DSM reconstruction and hydraulic conditioning}
\par All terrain products were processed in the Shanghai 2000 projected coordinate system and referenced to the Wusong vertical datum. A 1~m digital surface model (DSM) was generated from GF-7 forward- and backward-view stereo imagery acquired on 23 March 2022. The stereo image pair was first processed using dense stereo matching to estimate image disparities. The resulting disparity field was then converted to three-dimensional ground coordinates through standardized forward intersection using the rational polynomial coefficient (RPC) sensor model. The output point cloud was rasterized to a 1~m grid to produce the initial stereo-derived DSM.
\par The raw DSM was further processed to obtain a hydraulically effective terrain surface for two-dimensional rain-on-grid flood simulation. Because the stereo-derived DSM represents the visible urban surface, it contains non-ground objects and artefacts that are not necessarily consistent with overland-flow routing. Stripe artefacts and isolated elevation spikes were first removed using local elevation filters. A SAGA-based terrain filtering procedure was then applied to separate ground and non-ground components. In dense built-up areas, the initially extracted ground pixels were often fragmented because buildings, vegetation, elevated transport structures and stereo-matching artefacts interrupted the ground surface. We therefore reconstructed a continuous hydraulic base surface by reconnecting fragmented ground pixels according to local void density, hole size and spatial configuration, followed by gap filling of small discontinuities. This step was designed to recover a continuous relative terrain surface for flood routing rather than a survey-grade bare-earth DEM
\par Hydraulic conditioning was then imposed using road and water-network vectors derived from OpenStreetMap and auxiliary water-body layers. All vectors were projected to the terrain coordinate system and rasterized to the 1~m DSM grid. Long road features and river reaches were subdivided into local processing segments before elevation replacement. Segment boundaries were introduced at road intersections, river confluences, major geometric transitions and along overly long continuous features. This segment-wise strategy was used to avoid applying a single elevation statistic to internally heterogeneous roads or river reaches, thereby preserving local longitudinal elevation variations while suppressing stereo-derived artefacts.
\par For each road segment, valid DSM pixels within the corresponding rasterized road mask were extracted. A local lower-envelope elevation was then assigned to all road cells in the segment:
\[
z^{\mathrm{road}}_i =
\min \left\{z(x)\mid x\in M^{\mathrm{road}}_i,\ z(x)\ \mathrm{is\ valid}\right\},
\]
where \(M^{\mathrm{road}}_i\) is the mask of road segment \(i\), and \(z(x)\) is the DSM elevation at grid cell \(x\). This lower-envelope replacement was used to approximate the hydraulically effective ground-level road corridor. It reduces artificial road barriers caused by elevated decks, vehicles, vegetation, building-edge artefacts and the planimetric mismatch between road vectors and the stereo-derived visible road surface. The operation was intended to preserve road-level conveyance pathways for shallow overland flow, rather than to reconstruct detailed road engineering elevations.
\par For each river segment, valid DSM pixels within the rasterized river mask were extracted, and the median elevation was assigned to the river cells:
\[
z^{\mathrm{river}}_j =
\mathrm{median}\left\{z(x)\mid x\in M^{\mathrm{river}}_j,\ z(x)\ \mathrm{is\ valid}\right\},
\]
where \(M^{\mathrm{river}}_j\) is the mask of river segment \(j\). The median statistic was adopted because stereo matching over water surfaces is often unstable owing to specular reflection, weak texture and local occlusion, which can generate both extremely high and extremely low elevation values. Segment-wise median replacement suppresses these water-surface outliers while maintaining local drainage-corridor continuity.
\par Where road and river masks overlapped, river conditioning was given priority over road conditioning. In practice, river-corridor elevations were allowed to overwrite road-corridor elevations at road--river intersections. This priority rule was introduced because road vectors are planimetric representations and may cover bridge decks and underlying channels simultaneously. Preserving the river corridor prevents elevated road or bridge surfaces in the DSM from being interpreted as complete channel blockages in the two-dimensional hydraulic model.
\par Water polygons and buffered river polylines were further integrated to construct a continuous drainage skeleton. River buffers were defined according to river hierarchy and local channel width where available. The integrated water-network mask was used to reinforce the continuity of rivers, canals and connected water bodies. After road and river conditioning, remaining artificial depressions were corrected using a constrained priority-flood filling procedure. The maximum filling depth was limited to avoid removing plausible local storage depressions that may be hydrologically meaningful in dense urban areas. This step improved flow connectivity while preserving the storage function of real low-lying terrain.
\par Finally, dominant urban flow barriers were restored using building footprint and height data. Building footprints were rasterized to the 1~m grid, and building heights were used to reintroduce above-ground obstruction effects into the conditioned terrain. The final terrain therefore retained major urban barriers while removing artefacts that would otherwise disconnect drainage pathways or create unrealistic ponding. The conditioned 1~m terrain surface was used as the geometric basis for subsequent rain-on-grid hydrodynamic simulations.
\par The terrain-conditioning procedure was checked using terrain-based diagnostics. Elevation distributions within road and river masks were compared before and after conditioning using inter-percentile elevation ranges and median absolute deviation. Representative cross-sections were extracted across roads, river corridors, road--river intersections and dense built-up areas to verify that artificial barriers and water-surface outliers were reduced while major urban flow obstructions were retained. Additional implementation details, segmentation rules and representative terrain profiles are provided in the Supplementary Information.
\subsection{Deep-learning surrogate modelling}
We developed a deep-learning surrogate model to approximate the event-scale spatiotemporal response of the two-dimensional hydrodynamic simulator \citep{Bentivoglio2023HydraulicsBasedGNNFlood, Xu2025DeepNeuralOperatorUrbanInundation, Cao2025URNNUrbanFloodNowcasting}. For each rainfall event, the model takes rainfall forcing and static surface descriptors as inputs and predicts the corresponding sequence of water-depth fields generated by the process-based model. The learning problem is formulated as
\begin{equation}
\hat{\mathbf{Y}}_{1:T}
=
f_{\theta}
\left(
\mathbf{R}_{1:T}, \mathbf{S}
\right),
\end{equation}
where $\mathbf{R}_{1:T}$ denotes the rainfall sequence, $\mathbf{S}$ denotes the static surface-property stack, including terrain and infiltration-related parameters, and $\hat{\mathbf{Y}}_{1:T}$ is the predicted water-depth sequence. The hydrodynamic-model output $\mathbf{Y}_{1:T}$ was used as the supervision target.

The surrogate uses a hybrid CNN--Mamba architecture to represent spatial heterogeneity and temporal dependence in urban flood evolution. CNN-based modules extract spatial feature fields from rainfall forcing, terrain and land-surface descriptors, whereas recurrent Mamba state-space modules propagate latent states along the rainfall sequence \citep{Gu2023}. The convolutional encoder captures local inundation controls, including low-lying terrain, roads, buildings, surface discontinuities, and hydraulic connectivity. The Mamba module provides the temporal component required to condition each prediction on preceding rainfall and previously updated latent flood states. The architecture further combines an encoder--decoder structure, skip connections, and dilated convolutional context aggregation, allowing fine-scale spatial details to be retained while broader contributing-area information is incorporated \citep{Ronneberger2015, Yu2016}. This design enables the surrogate to represent both street-scale local accumulation patterns and neighbourhood-scale flow-contributing effects.

At each prediction step, the input consists of rainfall-history channels, prefix cumulative rainfall descriptors, and static surface attributes. The rainfall-history channels represent recent rainfall forcing, whereas the cumulative descriptors encode antecedent rainfall accumulation over multiple temporal lags. The static channels describe terrain and land-surface parameters that remain unchanged during an event. The encoder progressively downsamples the multi-channel input into hierarchical spatial feature fields, thereby enlarging the effective receptive field while preserving a pathway for high-resolution spatial reconstruction through decoder skip connections.

At each encoder level, a patch-level recurrent Mamba state-space module updates the latent representation. For a feature map $\mathbf{F}_{t}^{l}$ at time $t$ and level $l$, a learnable patch projection converts the spatial feature field into latent tokens,
\begin{equation}
\mathbf{U}_{t}^{l}
=
\mathcal{P}^{l}
\left(
\mathbf{F}_{t}^{l}
\right),
\end{equation}
where $\mathcal{P}^{l}$ denotes a level-specific patch embedding operator. Unlike fixed pooling, this projection learns how to aggregate local spatial information before temporal state updating. The projected tokens are then updated by a selective state-space model, which can be written in recurrent form as
\begin{equation}
\mathbf{h}_{t}^{l}
=
\bar{\mathbf{A}}_{t}^{l}\mathbf{h}_{t-1}^{l}
+
\bar{\mathbf{B}}_{t}^{l}\mathbf{U}_{t}^{l},
\end{equation}
\begin{equation}
\mathbf{V}_{t}^{l}
=
\bar{\mathbf{C}}_{t}^{l}\mathbf{h}_{t}^{l}
+
\bar{\mathbf{D}}_{t}^{l}\mathbf{U}_{t}^{l},
\end{equation}
where $\mathbf{h}_{t}^{l}$ is the latent recurrent state and $\mathbf{V}_{t}^{l}$ is the temporally updated token representation. The selective state-space formulation allows the effective transition and input--output projections to depend on the current token representation, so that the temporal update can vary with the evolving rainfall forcing and surface response.

In the implemented block, each patch token is processed by a one-step Mamba update that maintains both a short-range convolutional state and a longer-range state-space memory. The updated token representation is reshaped back into a spatial feature map, projected and upsampled to the corresponding encoder resolution, and added to the input feature map as a residual update:
\begin{equation}
\tilde{\mathbf{F}}_{t}^{l}
=
\mathcal{Q}^{l}
\left(
\mathbf{V}_{t}^{l}
\right),
\end{equation}
\begin{equation}
\mathbf{F}_{t,\mathrm{out}}^{l}
=
\phi^{l}
\left(
\mathbf{F}_{t}^{l}
+
\tilde{\mathbf{F}}_{t}^{l}
\right),
\end{equation}
where $\mathcal{Q}^{l}$ denotes the token-to-feature back-projection and $\phi^{l}$ denotes normalization and activation. This operation makes the Mamba block a temporally aware spatial operator that updates event-dependent latent states while preserving the pixel-scale spatial structure required for water-depth prediction.

A dilated convolutional context aggregation block is used to enlarge the spatial context without excessive loss of resolution. This module incorporates information from broader contributing areas and cross-neighbourhood flow interactions, complementing the local spatial features extracted by the encoder. The decoder then progressively restores the feature maps to the original spatial resolution through upsampling and convolutional reconstruction. Encoder features are transferred to the decoder through skip connections, allowing deep contextual representations to be combined with shallow spatial details:
\begin{equation}
\mathbf{Z}_{t}^{l-1}
=
\psi^{l}
\left(
\operatorname{Fuse}
\left[
\operatorname{Upsample}
\left(
\mathbf{Z}_{t}^{l}
\right),
\mathbf{E}_{t}^{l-1}
\right]
\right),
\end{equation}
where $\mathbf{Z}_{t}^{l}$ denotes the decoder feature at level $l$, $\mathbf{E}_{t}^{l-1}$ is the corresponding encoder feature, and $\psi^{l}$ represents a convolutional reconstruction unit. The final prediction head outputs the water-depth estimate using a convolutional layer followed by a Softplus activation:
\begin{equation}
\hat{\mathbf{Y}}_{t}
=
\operatorname{Softplus}
\left(
\operatorname{Conv}_{1 \times 1}
\left(
\mathbf{Z}_{t}^{0}
\right)
\right).
\end{equation}
This non-negative activation avoids physically invalid negative water depths while preserving differentiability during training.

The surrogate was trained using event-level tile sequences rather than independent single-time-step pairs, so that temporal dependencies could be learned over complete rainfall--flood response sequences. Six rainfall events were used for training. Each event was partitioned into $9{,}898$ tile sequences of $300 \times 300$ pixels, resulting in $59{,}388$ training samples in total. One independent event was used for validation, and three additional events were held out for testing. This event-wise split was designed to assess generalization across storm events rather than interpolation within the same rainfall realization. During training, each event sequence was processed in chronological order, and the recurrent state was carried forward within the same event, allowing earlier rainfall conditions to influence later predictions.

Invalid or nodata pixels were excluded from both optimization and evaluation using a binary validity mask. The training objective was defined using three complementary water-depth regression terms, targeting inundated-cell accuracy, domain-wide spatial consistency, and suppression of spurious shallow flooding in dry areas.

The first term is a wet-cell-weighted Smooth-L1 loss:
\begin{equation}
\mathcal{L}_{\mathrm{wet}}
=
\frac{
\sum_{t}\sum_{i}
m_{t,i} w_{t,i}
\rho
\left(
\hat{y}_{t,i}-y_{t,i}
\right)
}{
\sum_{t}\sum_{i}
m_{t,i} w_{t,i}
}.
\end{equation}
Here, $\rho(\cdot)$ denotes the Smooth-L1 penalty, $m_{t,i}$ is the valid-pixel mask, and $w_{t,i}$ assigns larger weights to inundated pixels. This term emphasizes water-depth accuracy in flooded cells, where depth errors are most relevant for inundation mapping and risk interpretation.

The second term is an all-pixel RMSE loss:
\begin{equation}
\mathcal{L}_{\mathrm{all}}
=
\sqrt{
\frac{
\sum_{t}\sum_{i}
m_{t,i}
\left(
\hat{y}_{t,i}-y_{t,i}
\right)^2
}{
\sum_{t}\sum_{i}
m_{t,i}
}
+
\epsilon
}.
\end{equation}
This term provides a global constraint over all valid pixels and helps maintain spatial consistency in the predicted water-depth field across both inundated and non-inundated areas.

The third term penalizes false-positive water depths:
\begin{equation}
\mathcal{L}_{\mathrm{dry}}
=
\sqrt{
\frac{
\sum_{(t,i)\in\Omega_{\mathrm{dry}}}
\left[
\max
\left(
\hat{y}_{t,i}-\tau_{\mathrm{dry}},0
\right)
\right]^2
}{
|\Omega_{\mathrm{dry}}|
}
+
\epsilon
}.
\end{equation}
Here, $\Omega_{\mathrm{dry}}$ denotes the set of valid dry pixels, $\tau_{\mathrm{dry}}$ is a small tolerance for residual water depth, and $\epsilon$ is used for numerical stability.

The total training loss is then defined as:
\begin{equation}
\mathcal{L}_{\mathrm{total}}
=
\lambda_{\mathrm{wet}}\mathcal{L}_{\mathrm{wet}}
+
\lambda_{\mathrm{all}}\mathcal{L}_{\mathrm{all}}
+
\lambda_{\mathrm{dry}}\mathcal{L}_{\mathrm{dry}},
\end{equation}
where $\lambda_{\mathrm{wet}}$, $\lambda_{\mathrm{all}}$, and $\lambda_{\mathrm{dry}}$ are weighting coefficients controlling the relative contributions of the inundated-cell accuracy term, the domain-wide consistency term, and the dry-area suppression term, respectively.

In these equations, $\hat{y}_{t,i}$ and $y_{t,i}$ are the predicted and target water depths at pixel $i$ and time $t$, respectively. The three loss components impose complementary constraints: $\mathcal{L}_{\mathrm{wet}}$ focuses learning on inundated pixels, $\mathcal{L}_{\mathrm{all}}$ preserves domain-wide depth consistency, and $\mathcal{L}_{\mathrm{dry}}$ suppresses unrealistic water-depth predictions in dry cells. Model performance was monitored on the independent validation event after each epoch, and the best-performing epoch was retained for final testing.

\section{Limitations}
\par This study focuses on pluvial urban flooding and employs a pure 2D surface representation; consequently, it does not explicitly resolve compound flooding mechanisms (e.g., concurrent riverine flooding and storm surge) nor the three-dimensional connectivity of water pathways and storage in dense cities (e.g., underground garages, tunnels and metro systems). Extending the framework to these settings will require additional boundary-condition datasets, model configurations that represent river--floodplain exchange and engineered controls, and potentially coupled surface--subsurface or urban-specific 3D formulations to capture enclosed and subsurface inundation processes at city scale. In addition, the present surrogate remains primarily predictive: it learns the rainfall--terrain--inundation mapping generated by the hydrodynamic model, but does not yet explicitly represent how the urban water system evolves under diverse perturbations or interventions. Future work could therefore extend the framework toward state-evolving and intervention-aware representations, enabling more explicit counterfactual scenario analysis beyond prediction alone.

\section{Discussion and conclusion}\label{sec13}
\par Urban flood prediction over large, high-resolution domains should not be judged by accuracy and computational speed alone. For public-interest applications, practical value also depends on affordability, scalability and transferability, particularly in data-scarce cities. Methods that are only marginally more accurate but substantially more demanding in data, calibration and implementation may be less useful in practice than approaches that can be deployed more widely and sustained over time. Model evaluation should therefore extend beyond accuracy and runtime to include data dependence, calibration burden, operational maintainability and cross-city applicability. Under real-world constraints, a limited loss in peak accuracy or efficiency may be acceptable if it substantially improves usability and supports implementation at scale.

\par Our results show that decision-relevant urban flood prediction can still be achieved under limited data conditions when terrain representation preserves hydraulic connectivity and parameterization remains physically interpretable. By restoring key surface-flow pathways and constraining runoff-related parameters with observable land-surface properties, the framework provides a transferable basis for flood analysis in data-constrained urban settings. More broadly, it supports more scalable assessment of inundation depth and drainage dynamics where conventional data-intensive workflows are difficult to implement, thereby extending actionable prediction capacity beyond a small number of well-instrumented cities.

\par Further gains in urban flood forecasting will depend not only on advances in hydraulic and data-driven models, but also on improvements in extreme rainfall prediction, where highly accurate and operationally robust solutions remain limited.

\backmatter

Please refer to Journal-level guidance for any specific requirements.
\section*{Data availability}
The land-cover data used in this study are available from Dynamic World at https://dynamicworld.app/. The water-network, building, and road data used in this study were obtained from OpenStreetMap and are available at https://www.openstreetmap.org/. Additional building information was obtained from the China Multi-Attribute Building Dataset (CMAB), available at https://doi.org/10.6084/m9.figshare.27992417.

\section*{Code availability}
\par The core codes for the deep learning model used including the trained
model and weights are available at https://github.com/TseNam113/Huayu-Urban. Further codes are available from the corresponding authors upon request.
\par Two-dimensional rain-on-grid hydrodynamic simulations were performed using HEC-RAS v.6.6, the Hydrologic Engineering Center’s River Analysis System developed by the U.S. Army Corps of Engineers Hydrologic Engineering Center. HEC-RAS is publicly available and can be downloaded without charge from the official HEC website: https://www.hec.usace.army.mil/software/hec-ras/. No modifications were made to the HEC-RAS source code.

\bibliography{sn-bibliography}

@article{Brown2022DynamicWorld,
  title   = {Dynamic World, Near real-time global 10 m land use land cover mapping},
  author  = {Brown, Christopher F. and Brumby, Steven P. and Guzder-Williams, Brookie and Birch, Tanya and Hyde, Samantha Brooks and Mazzariello, Joseph and Czerwinski, Wanda and Pasquarella, Valerie J. and Haertel, Robert and Ilyushchenko, Simon and Schwehr, Kurt and Weisse, Mikaela and Stolle, Fred and Hanson, Craig and Guinan, Oliver and Moore, Rebecca and Tait, Alexander M.},
  journal = {Scientific Data},
  volume  = {9},
  number  = {1},
  pages   = {251},
  year    = {2022},
  doi     = {10.1038/s41597-022-01307-4}
}

@misc{OpenStreetMap2025,
  author       = {{OpenStreetMap contributors}},
  title        = {{OpenStreetMap}},
  year         = {2025},
  howpublished = {Open data under the Open Data Commons Open Database License (ODbL)},
  note         = {Accessed on 25 Jun 2025}
}

@article{Zhang2025CMAB,
  author  = {Zhang, Yecheng and Zhao, Huimin and Long, Ying},
  title   = {{CMAB}: A Multi-Attribute Building Dataset of China},
  journal = {Scientific Data},
  volume  = {12},
  pages   = {430},
  year    = {2025},
  doi     = {10.1038/s41597-025-04730-5}
}

@article{Balaian2024UrbanFormFlooding,
  author  = {Balaian, Sarah K. and Sanders, Brett F. and Abdolhosseini Qomi, Mohammad Javad},
  title   = {How urban form impacts flooding},
  journal = {Nature Communications},
  year    = {2024},
  volume  = {15},
  pages   = {6911},
  doi     = {10.1038/s41467-024-50347-4}
}

@article{Rentschler2022FloodExposurePoverty,
  author = {Rentschler, J. and Salhab, M. and Jafino, B. A.},
  title = {Flood exposure and poverty in 188 countries},
  journal = {Nature Communications},
  year = {2022},
  volume = {13},
  number = {1},
  pages = {3527},
  doi = {10.1038/s41467-022-30727-4},
  url = {https://doi.org/10.1038/s41467-022-30727-4}
}

@article{Yang2025HospitalizationFloods,
  author = {Yang, Z. and Huang, W. and McKenzie, J. E. and others},
  title = {Hospitalization risks associated with floods in a multi-country study},
  journal = {Nature Water},
  year = {2025},
  volume = {3},
  pages = {561--570},
  doi = {10.1038/s44221-025-00425-8},
  url = {https://doi.org/10.1038/s44221-025-00425-8}
}

@article{Rentschler2023RapidUrbanGrowthFloodZones,
  author = {Rentschler, J. and Avner, P. and Marconcini, M. and others},
  title = {Global evidence of rapid urban growth in flood zones since 1985},
  journal = {Nature},
  year = {2023},
  volume = {622},
  pages = {87--92},
  doi = {10.1038/s41586-023-06468-9},
  url = {https://doi.org/10.1038/s41586-023-06468-9}
}

@article{Guo2021UrbanSurfaceWaterFloodModellingReview,
  author = {Guo, K. and Guan, M. and Yu, D.},
  title = {Urban surface water flood modelling -- a comprehensive review of current models and future challenges},
  journal = {Hydrology and Earth System Sciences},
  year = {2021},
  volume = {25},
  pages = {2843--2860},
  doi = {10.5194/hess-25-2843-2021},
  url = {https://doi.org/10.5194/hess-25-2843-2021}
}

@article{Piadeh2022RealTimeUrbanDrainageFloodForecasting,
  author = {Piadeh, F. and Azevedo, A. R. and Amaro, R. and others and Saldarriaga, J.},
  title = {A critical review of real-time modelling of flood forecasting in urban drainage systems},
  journal = {Journal of Hydrology},
  year = {2022},
  volume = {607},
  pages = {127476},
  doi = {10.1016/j.jhydrol.2022.127476},
  url = {https://doi.org/10.1016/j.jhydrol.2022.127476}
}

@article{Bodoque2023ProbabilisticMappingInequitable,
  author = {Bodoque, Jose M. and Esteban-Mu{\~n}oz, {\'A}lvaro and Ballesteros-C{\'a}novas, Juan A.},
  title = {Overlooking probabilistic mapping renders urban flood risk management inequitable},
  journal = {Communications Earth \& Environment},
  year = {2023},
  volume = {4},
  pages = {279},
  doi = {10.1038/s43247-023-00940-0},
  url = {https://doi.org/10.1038/s43247-023-00940-0}
}

@article{Ghimire2013Fast2DUrbanPluvialCA,
  author = {Ghimire, Bidur and Chen, Albert S. and Guidolin, Michele and Keedwell, Edward C. and Djordjevi{\'c}, Slobodan and Savi{\'c}, Dragan A.},
  title = {Formulation of a fast 2D urban pluvial flood model using a cellular automata approach},
  journal = {Journal of Hydroinformatics},
  year = {2013},
  volume = {15},
  number = {3},
  pages = {676--686},
  doi = {10.2166/hydro.2012.245},
  url = {https://doi.org/10.2166/hydro.2012.245}
}

@article{Bentivoglio2023HydraulicsBasedGNNFlood,
  author = {Bentivoglio, R. and Isufi, E. and Jonkman, S. N. and others},
  title = {Rapid spatio-temporal flood modelling via hydraulics-based graph neural networks},
  journal = {Hydrology and Earth System Sciences},
  year = {2023},
  volume = {27},
  pages = {4227--4246},
  doi = {10.5194/hess-27-4227-2023},
  url = {https://doi.org/10.5194/hess-27-4227-2023}
}

@article{Xu2025DeepNeuralOperatorUrbanInundation,
  author = {Xu, X. and Zhao, M. and Liu, Y. and others},
  title = {Urban inundation prediction via deep neural operator with spatial-temporal mesh},
  journal = {Journal of Hydrology},
  year = {2025},
  volume = {661},
  pages = {133705},
  doi = {10.1016/j.jhydrol.2025.133705},
  url = {https://doi.org/10.1016/j.jhydrol.2025.133705}
}

@article{Ravuri2021DeepGenerativeNowcasting,
  author = {Ravuri, S. and Lenc, K. and Willson, M. and others},
  title = {Skilful precipitation nowcasting using deep generative models of radar},
  journal = {Nature},
  year = {2021},
  volume = {597},
  pages = {672--677},
  doi = {10.1038/s41586-021-03854-z},
  url = {https://doi.org/10.1038/s41586-021-03854-z}
}

@article{Lam2023LearningMediumRangeForecasting,
  author = {Lam, Remi and others},
  title = {Learning skillful medium-range global weather forecasting},
  journal = {Science},
  year = {2023},
  volume = {382},
  pages = {1416--1421},
  doi = {10.1126/science.adi2336},
  url = {https://doi.org/10.1126/science.adi2336}
}

@article{Bi2023AccurateMediumRange3DNN,
  author = {Bi, K. and Xie, L. and Zhang, H. and others},
  title = {Accurate medium-range global weather forecasting with 3D neural networks},
  journal = {Nature},
  year = {2023},
  volume = {619},
  pages = {533--538},
  doi = {10.1038/s41586-023-06185-3},
  url = {https://doi.org/10.1038/s41586-023-06185-3}
}

@article{Nearing2024GlobalPredictionExtremeFloods,
  author = {Nearing, G. and Cohen, D. and Dube, V. and others},
  title = {Global prediction of extreme floods in ungauged watersheds},
  journal = {Nature},
  year = {2024},
  volume = {627},
  pages = {559--563},
  doi = {10.1038/s41586-024-07145-1},
  url = {https://doi.org/10.1038/s41586-024-07145-1}
}

@incollection{Sanders2017HydrodynamicModelingUrbanFloodFlows,
  author = {Sanders, Brett F.},
  title = {Hydrodynamic Modeling of Urban Flood Flows and Disaster Risk Reduction},
  booktitle = {Oxford Research Encyclopedia of Natural Hazard Science},
  publisher = {Oxford University Press},
  year = {2017},
  doi = {10.1093/acrefore/9780199389407.013.127},
  url = {https://doi.org/10.1093/acrefore/9780199389407.013.127}
}

@article{Jiang2022DEMTreatmentUrbanFlood,
  author = {Jiang, H. and Liu, X. and Li, X. and others},
  title = {Understanding the impact of DEM error caused by building treatment on urban flood simulation},
  journal = {Journal of Hydrology: Regional Studies},
  year = {2022},
  volume = {40},
  pages = {101122},
  doi = {10.1016/j.ejrh.2022.101122},
  url = {https://doi.org/10.1016/j.ejrh.2022.101122}
}

@article{Su2022HighResFloodSimulationRemoteSensingCrowdsourcing,
  author = {Su, F. and Zhou, H. and Wang, Y. and others},
  title = {High-resolution flood simulation for urban areas by coupling remote sensing and crowdsourcing data},
  journal = {Frontiers in Earth Science},
  year = {2022},
  volume = {9},
  pages = {756198},
  doi = {10.3389/feart.2021.756198},
  url = {https://doi.org/10.3389/feart.2021.756198}
}

@article{Cao2025URNNUrbanFloodNowcasting,
  author = {Cao, Z. and Deng, Z. and Wang, L. and others},
  title = {U-RNN: A deep learning-based urban flood nowcasting model with radar rainfall input and temporal forecasting},
  journal = {Journal of Hydrology},
  year = {2025},
  volume = {659},
  pages = {133117},
  doi = {10.1016/j.jhydrol.2025.133117},
  url = {https://doi.org/10.1016/j.jhydrol.2025.133117}
}

@article{Chen2024UrbanInundationRapidPredictionMLRainPattern,
  author = {Chen, Z. and Yuan, W. and Zhu, Y. and others},
  title = {Urban inundation rapid prediction using machine learning and rainfall pattern recognition},
  journal = {Journal of Hydrology},
  year = {2024},
  volume = {630},
  pages = {131059},
  doi = {10.1016/j.jhydrol.2024.131059},
  url = {https://doi.org/10.1016/j.jhydrol.2024.131059}
}

@article{Li2023ApproximationSewerDrainageEffect,
  author = {Li, Z. and Rong, L. and Chen, X. and others},
  title = {Approximation of sewer drainage effect in 2D urban flood models based on digital elevation model depression filling},
  journal = {Frontiers in Environmental Science},
  year = {2023},
  volume = {11},
  pages = {1134985},
  doi = {10.3389/fenvs.2023.1134985},
  url = {https://doi.org/10.3389/fenvs.2023.1134985}
}

@article{Xing2022DrainageLossStreetView,
  author = {Xing, J. and Huo, J. and Li, Z. and others},
  title = {Investigation on the drainage loss by road facilities based on drainage effect assessment model and street view images},
  journal = {Journal of Hydrology},
  year = {2022},
  volume = {604},
  pages = {127365},
  doi = {10.1016/j.jhydrol.2021.127365},
  url = {https://doi.org/10.1016/j.jhydrol.2021.127365}
}

@article{Balica2012FloodVulnerabilityIndexCoastalCities,
  author  = {Balica, Stefan F. and Wright, Nigel G. and van der Meulen, Frank},
  title   = {A flood vulnerability index for coastal cities and its use in assessing climate change impacts},
  journal = {Natural Hazards},
  year    = {2012},
  volume  = {64},
  pages   = {73--105},
  doi     = {10.1007/s11069-012-0234-1},
  url     = {https://doi.org/10.1007/s11069-012-0234-1}
}

@article{Zhu2025UrbanMorphologyPluvialFlooding,
  title   = {The influence of urban morphological changes on pluvial flooding during urban expansion},
  author  = {Zhu, Yue and Burlando, Paolo and Zhang, Ye and Chi, Dengkai and Wang, Jing and Qiu, Yeshan and Bonatesta, Matteo and Zou, Wenyue and Gei{\ss}, Christian and Tan, Yok Puay and Fatichi, Simone},
  journal = {Sustainable Cities and Society},
  volume  = {135},
  pages   = {107018},
  year    = {2025},
  issn    = {2210-6707},
  doi     = {10.1016/j.scs.2025.107018}
}

@article{Alves2019GBG,
  title   = {Assessing the Co-Benefits of Green-Blue-Grey Infrastructure for Sustainable Urban Flood Risk Management},
  author  = {Alves, Alida and Gersonius, Berry and Kapelan, Zoran and Vojinovic, Zoran and Sanchez, Arlex},
  journal = {Journal of Environmental Management},
  volume  = {239},
  pages   = {244--254},
  year    = {2019},
  doi     = {10.1016/j.jenvman.2019.03.036}
}

@article{Wang2018UrbanFeatures,
  title   = {An integrated framework for high-resolution urban flood modelling considering multiple information sources and urban features},
  author  = {Wang, Yuntao and Chen, Albert S. and Fu, Guangtao and Djordjevi{\'c}, Slobodan and Zhang, Chi and Savi{\'c}, Dragan A.},
  journal = {Environmental Modelling \& Software},
  volume  = {107},
  pages   = {85--95},
  year    = {2018},
  doi     = {10.1016/j.envsoft.2018.06.010}
}

@article{Leitao2016UrbanDEM,
  title   = {Assessing the quality of digital elevation models obtained from mini unmanned aerial vehicles for overland flow modelling in urban areas},
  author  = {Leit{\~a}o, Jo{\~a}o P. and Moy de Vitry, Matthew and Scheidegger, Andreas and Rieckermann, J{\"o}rg},
  journal = {Hydrology and Earth System Sciences},
  volume  = {20},
  pages   = {1637--1653},
  year    = {2016},
  doi     = {10.5194/hess-20-1637-2016}
}

@article{Geng2024Microtopography,
  title   = {The influence of microtopography to road inundation caused by extreme flood},
  author  = {Geng, Yanfen and Zhong, Yingmeng and Huang, Xiao and Liu, Peng and Wang, Zhili},
  journal = {Science of The Total Environment},
  volume  = {927},
  pages   = {172004},
  year    = {2024},
  doi     = {10.1016/j.scitotenv.2024.172004}
}

@article{Noh2018HyperResolution,
  title   = {Hyper-resolution 1D--2D urban flood modelling using LiDAR data and hybrid parallelization},
  author  = {Noh, Seong Jin and Lee, Jun-Hak and Lee, Seungsoo and Kawaike, Kenji and Seo, Dong-Jun},
  journal = {Environmental Modelling \& Software},
  volume  = {103},
  pages   = {131--145},
  year    = {2018},
  doi     = {10.1016/j.envsoft.2018.02.008}
}

@article{Xing2022DEMCorrection,
  title   = {Improving the performance of city-scale hydrodynamic flood modelling through a GIS-based DEM correction method},
  author  = {Xing, Y. and Chen, H. and Liang, Q. and others},
  journal = {Natural Hazards},
  volume  = {112},
  pages   = {2313--2335},
  year    = {2022},
  doi     = {10.1007/s11069-022-05267-1}
}

@article{Bates2022,
  author  = {Bates, Paul D.},
  title   = {Flood Inundation Prediction},
  journal = {Annual Review of Fluid Mechanics},
  year    = {2022},
  volume  = {54},
  pages   = {287--315},
  doi     = {10.1146/annurev-fluid-030121-113138},
  url     = {https://doi.org/10.1146/annurev-fluid-030121-113138}
}

@article{Teng2017,
  author  = {Teng, J. and Jakeman, A. J. and Vaze, J. and Croke, B. F. W. and Dutta, D. and Kim, S.},
  title   = {Flood inundation modelling: A review of methods, recent advances and uncertainty analysis},
  journal = {Environmental Modelling \& Software},
  year    = {2017},
  volume  = {90},
  pages   = {201--216},
  doi     = {10.1016/j.envsoft.2017.01.006},
  url     = {https://doi.org/10.1016/j.envsoft.2017.01.006}
}

@article{Costabile2021,
  author  = {Costabile, Pierfranco and Costanzo, Carmelina and Ferraro, Domenico and Barca, Pierfrancesco},
  title   = {Is HEC-RAS 2D accurate enough for storm-event hazard assessment? Lessons learnt from a benchmarking study based on rain-on-grid modelling},
  journal = {Journal of Hydrology},
  year    = {2021},
  volume  = {603},
  pages   = {126962},
  doi     = {10.1016/j.jhydrol.2021.126962},
  url     = {https://doi.org/10.1016/j.jhydrol.2021.126962}
}

@article{Ivanov2021,
  author  = {Ivanov, Valeriy Y. and Xu, Donghui and Dwelle, M. Chase and Sargsyan, Khachik and Wright, Daniel B. and Katopodes, Nikolaos and Kim, Jongho and Tran, Vinh Ngoc and Warnock, April and Fatichi, Simone and Burlando, Paolo and Caporali, Enrica and Restrepo, Pedro and Sanders, Brett F. and Chaney, Molly M. and Nunes, Ana B. and Nardi, Fernando and Vivoni, Enrique R. and Istanbulluoglu, Erkan and Bisht, Gautam and Bras, Rafael L.},
  title   = {Breaking Down the Computational Barriers to Real-Time Urban Flood Forecasting},
  journal = {Geophysical Research Letters},
  year    = {2021},
  volume  = {48},
  number  = {20},
  pages   = {e2021GL093585},
  doi     = {10.1029/2021GL093585},
  url     = {https://doi.org/10.1029/2021GL093585}
}

@article{Ming2020,
  author  = {Ming, Xiaodong and Liang, Qiuhua and Xia, Xilin and Li, Dingmin and Fowler, Hayley J.},
  title   = {Real-Time Flood Forecasting Based on a High-Performance 2-D Hydrodynamic Model and Numerical Weather Predictions},
  journal = {Water Resources Research},
  year    = {2020},
  volume  = {56},
  number  = {7},
  pages   = {e2019WR025583},
  doi     = {10.1029/2019WR025583},
  url     = {https://doi.org/10.1029/2019WR025583}
}

@article{Fraehr2023,
  author  = {Fraehr, Niels and Wang, Quan J. and Wu, Wenyan and Nathan, Rory},
  title   = {Supercharging hydrodynamic inundation models for instant flood insight},
  journal = {Nature Water},
  year    = {2023},
  volume  = {1},
  number  = {10},
  pages   = {835--843},
  doi     = {10.1038/s44221-023-00132-2},
  url     = {https://doi.org/10.1038/s44221-023-00132-2}
}

@article{Zahura2020,
  author  = {Zahura, Faria Tuz and Goodall, Jonathan L. and Sadler, Jeffrey M. and Shen, Yawen and Morsy, Mohamed M. and Behl, Madhur},
  title   = {Training Machine Learning Surrogate Models From a High-Fidelity Physics-Based Model: Application for Real-Time Street-Scale Flood Prediction in an Urban Coastal Community},
  journal = {Water Resources Research},
  year    = {2020},
  volume  = {56},
  number  = {10},
  pages   = {e2019WR027038},
  doi     = {10.1029/2019WR027038},
  url     = {https://doi.org/10.1029/2019WR027038}
}

@article{Fraehr2024,
  author  = {Fraehr, Niels and Wang, Quan J. and Wu, Wenyan and Nathan, Rory},
  title   = {Assessment of surrogate models for flood inundation: The physics-guided LSG model vs. state-of-the-art machine learning models},
  journal = {Water Research},
  year    = {2024},
  volume  = {252},
  pages   = {121202},
  doi     = {10.1016/j.watres.2024.121202},
  url     = {https://doi.org/10.1016/j.watres.2024.121202}
}

@inproceedings{Ronneberger2015,
  author    = {Ronneberger, Olaf and Fischer, Philipp and Brox, Thomas},
  title     = {U-Net: Convolutional Networks for Biomedical Image Segmentation},
  booktitle = {Medical Image Computing and Computer-Assisted Intervention -- MICCAI 2015},
  series    = {Lecture Notes in Computer Science},
  volume    = {9351},
  pages     = {234--241},
  publisher = {Springer},
  address   = {Cham},
  year      = {2015},
  url          = {http://arxiv.org/abs/1505.04597},
}

@inproceedings{Gu2023,
  author    = {Gu, Albert and Dao, Tri},
  title     = {Mamba: Linear-Time Sequence Modeling with Selective State Spaces},
  booktitle = {Proceedings of the First Conference on Language Modeling},
  year      = {2024},
  url       = {https://openreview.net/forum?id=tEYskw1VY2}
}

@inproceedings{Yu2016,
  author    = {Yu, Fisher and Koltun, Vladlen},
  title     = {Multi-Scale Context Aggregation by Dilated Convolutions},
  booktitle = {International Conference on Learning Representations},
  year      = {2016},
  url       = {https://arxiv.org/abs/1511.07122}
}

@article{Najafi2024,
  author  = {Najafi, Husain and Shrestha, Pallav Kumar and Rakovec, Oldrich and Apel, Heiko and Vorogushyn, Sergiy and Kumar, Rohini and Thober, Stephan and Merz, Bruno and Samaniego, Luis},
  title   = {High-resolution impact-based early warning system for riverine flooding},
  journal = {Nature Communications},
  year    = {2024},
  volume  = {15},
  pages   = {3726},
  doi     = {10.1038/s41467-024-48065-y},
  url     = {https://doi.org/10.1038/s41467-024-48065-y}
}

@article{Bao2025,
  author  = {Bao, Daoyang and Xue, Z. George and Hiatt, Matthew and Xu, Kehui and Harris, Courtney K. and Trepanier, Jill C.},
  title   = {A machine learning-based prediction-to-map framework for rapid and accurate spatial flood prediction},
  journal = {npj Natural Hazards},
  year    = {2025},
  volume  = {2},
  pages   = {71},
  doi     = {10.1038/s44304-025-00122-2},
  url     = {https://doi.org/10.1038/s44304-025-00122-2}
}

@article{hale2026transformative,
  author  = {Hale, Rebecca L. and Capps, Krista and Cook, Elizabeth M. and Scarlett, Rachel},
  title   = {Transformative adaptation needed to break cycles of inequitable urban flood management},
  journal = {Nature Water},
  year    = {2026},
  volume  = {4},
  pages   = {147--157},
  doi     = {10.1038/s44221-025-00569-7}
}

@article{sanchezmurillo2026whiplash,
  author  = {S{\'a}nchez-Murillo, Ricardo and Birkel, Christian and Gimeno, Luis and Mej{\'i}a-Gonz{\'a}lez, Miguel A. and Herrera, Dimitris A. and Kirchheim, Roberto and Gastmans, Didier},
  title   = {Rapid drought-to-flood weather whiplash amplifies climate change governance failure},
  journal = {Nature Water},
  year    = {2026},
  doi     = {10.1038/s44221-026-00653-6}
}

@article{wang2025synchronized,
  author  = {Wang, Hui-Min and He, Xiaogang},
  title   = {Spatially synchronized structures of global hydroclimatic extremes},
  journal = {Nature Water},
  year    = {2025},
  volume  = {3},
  pages   = {1376--1388},
  doi     = {10.1038/s44221-025-00520-w}
}

@article{garridobaserba2024decentralization,
  author  = {Garrido-Baserba, Manel and Sedlak, David L. and Molinos-Senante, Maria and Barnosell, Irene and Schraa, Oliver and Rosso, Diego and Verdaguer, Marta and Poch, Manel},
  title   = {Using water and wastewater decentralization to enhance the resilience and sustainability of cities},
  journal = {Nature Water},
  year    = {2024},
  volume  = {2},
  pages   = {953--974},
  doi     = {10.1038/s44221-024-00303-9}
}

@article{wing2022inequitable,
  author  = {Wing, Oliver E. J. and Lehman, William and Bates, Paul D. and Sampson, Christopher C. and Quinn, Niall and Smith, Andrew M. and Neal, Jeffrey C. and Porter, Jeremy R. and Kousky, Carolyn},
  title   = {Inequitable patterns of {US} flood risk in the Anthropocene},
  journal = {Nature Climate Change},
  year    = {2022},
  volume  = {12},
  pages   = {156--162},
  doi     = {10.1038/s41558-021-01265-6}
}

@article{lee2024physicsinformed,
  author  = {Lee, Cheng-Chun and Huang, Lipai and Antolini, Federico and Garcia, Matthew and Juan, Andrew and Brody, Samuel D. and Mostafavi, Ali},
  title   = {Predicting peak inundation depths with a physics informed machine learning model},
  journal = {Scientific Reports},
  year    = {2024},
  volume  = {14},
  pages   = {14826},
  doi     = {10.1038/s41598-024-65570-8}
}

@article{hacesgarcia2025surrogates,
  author  = {Haces-Garcia, Francisco and Ross, Natalya and Glennie, Craig L. and Rifai, Hanadi S. and Hoskere, Vedhus and Ekhtari, Nima},
  title   = {Rapid {2D} hydrodynamic flood modeling using deep learning surrogates},
  journal = {Journal of Hydrology},
  year    = {2025},
  volume  = {651},
  pages   = {132561},
  doi     = {10.1016/j.jhydrol.2024.132561}
}

@article{schubert2012building,
  author  = {Schubert, Jochen E. and Sanders, Brett F.},
  title   = {Building treatments for urban flood inundation models and implications for predictive skill and modeling efficiency},
  journal = {Advances in Water Resources},
  year    = {2012},
  volume  = {41},
  pages   = {49--64},
  doi     = {10.1016/j.advwatres.2012.02.012}
}

\section*{Acknowledgements}
This work was supported by the National Natural Science Foundation of China (Grant Nos. W2412140, and 42230505) and the International Research Center of Big Data for Sustainable Development Goals (Grant No. CBAS2022GSP07). We gratefully acknowledge the Shanghai Surveying and Mapping Institute, and the Shanghai Water Authority for providing valuable datasets that supported the development, calibration and evaluation of this study. 

\section*{Author contributions}

A.X.: Conceptualization, Methodology, Software, Validation, Formal analysis, Investigation, Data curation, Visualization, Writing--original draft. \\
T.N.: Data curation, Validation, Methodology, Formal analysis, Investigation, Writing--review and editing. \\
L.Y.: Supervision, Conceptualization, Methodology, Resources, Writing--review and editing. \\
J.L.: Data curation, Software, Technical support, Writing--review and editing. \\
T.L.: Data curation, Writing--review and editing. \\
M.L.: Supervision, Project administration, Resources, Funding acquisition, Writing--review and editing. \\
A.X. and T.N. contributed equally to this work. All authors reviewed and approved the final manuscript.\\

\section*{Competing interests}
We declare the authors have no competing interests as defined
by Nature Research, or other interests that might be perceived to
influence the interpretation of the article.

\end{document}


\tableofcontents
\clearpage

\section{Supplementary Result Figures and Discussion}

\subsection{Terrain conditioning result}
\begin{figure}[H]
  \centering
  \includegraphics[width=\linewidth]{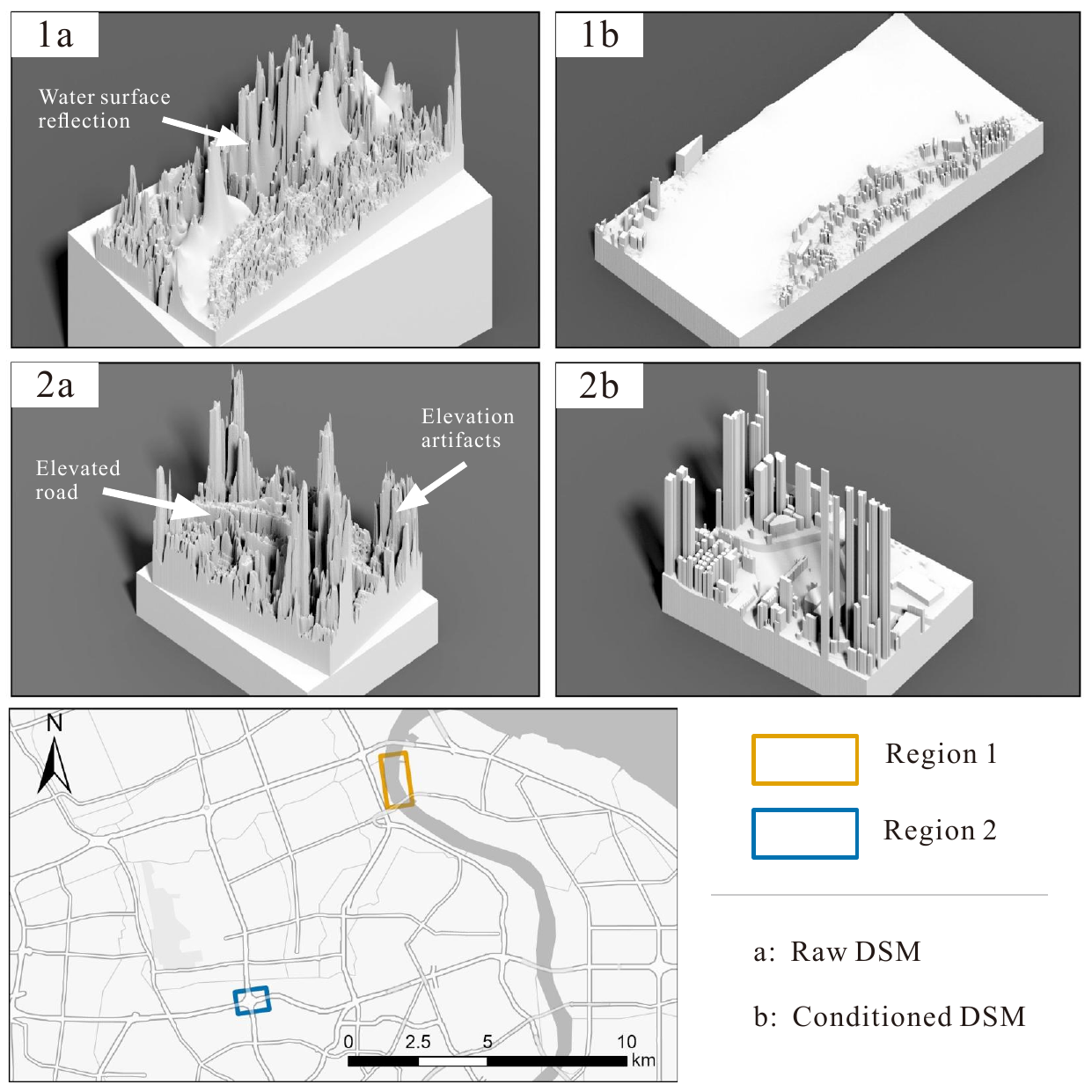}
  \caption{Representative effects of metre-scale terrain conditioning. Left, locations of two representative urban subregions: Region 1 in the Huangpu River corridor and Region 2 at the interchange of the Inner Ring Elevated Road and the North--South Elevated Road. Raw DSM patches (1a, 2a) contain artefacts caused by water-surface reflection, stereo reconstruction errors and elevated-structure interference, which can introduce false barriers and disconnected flow paths. After conditioning (1b, 2b), these artefacts are reduced, road and river conveyance structures are made hydraulically continuous, and major urban flow barriers are preserved. Basemap sources: Esri, TomTom, Garmin, FAO, NOAA, USGS, \copyright OpenStreetMap contributors, and the GIS User Community.}
  \label{fig:terrain}
\end{figure}

\subsection{Point-based validation results}
\begin{table}[H]
\centering
\caption{
Site-specific and pooled RMSEs between simulated and observed inundation depths
during the Bebinca--Pulasan event. The Jiangxi Middle Road--Beijing East Road
intersection was used for calibration, while the remaining intersections were
used for validation. The overall pooled RMSE was calculated using all matched
calibration and validation observations.
}
\label{tab:site_rmse}
\small
\setlength{\tabcolsep}{4pt}
\renewcommand{\arraystretch}{1.12}
\begin{tabularx}{\textwidth}{@{}lX>{\raggedright\arraybackslash}p{0.20\textwidth}cc@{}}
\toprule
Site & Intersection & Role & $n$ & RMSE (m) \\
\midrule
Site 1 & Jiangxi Middle Road--Beijing East Road & Calibration & 3 & 0.033 \\
Site 2 & Xiangyanqiao Road--Linping North Road & Validation & 2 & 0.007 \\
Site 3 & Tianlin Road--Hongcao Road & Validation & 1 & 0.022 \\
Site 4 & Zhongshan West Road--Hongqiao Road & Validation & 3 & 0.083 \\
\midrule
All sites & All matched observations & Calibration + validation & 9 & 0.052 \\
\bottomrule
\end{tabularx}
\end{table}
\par For the Tianlin Road--Hongcao Road and Zhongshan West Road--Hongqiao Road intersections, we additionally examined the temporal correspondence between simulated and observed water-depth records. The simulated water-depth series showed closer agreement with the observations when delayed by approximately 2--3 h. This exploratory temporal-shift comparison suggests that part of the mismatch may be associated with rainfall-forcing timing uncertainty rather than solely with water-depth magnitude errors. Because the model was driven by station-based rainfall observations, the input rainfall may not fully capture the local timing and spatial heterogeneity of rainfall at individual intersections. The original time-matched RMSEs are therefore reported as the primary validation statistics, while the 3 h shifted comparison is treated only as a sensitivity analysis of rainfall-forcing uncertainty.
\begin{table}[H]
\centering
\caption{
Temporal-shift sensitivity of RMSEs at validation intersections showing apparent
timing offsets during the Bebinca--Pulasan event. A positive delay indicates that
the simulated water-depth series was shifted later by the specified number of
hours before comparison with the observed records. The original time-matched
RMSEs are retained as the primary validation statistics; the shifted RMSEs are
reported only as an exploratory assessment of rainfall-forcing timing uncertainty.
}
\label{tab:temporal_shift_rmse}
\small
\setlength{\tabcolsep}{4pt}
\renewcommand{\arraystretch}{1.12}
\begin{tabularx}{\textwidth}{@{}lXcrrrr@{}}
\toprule
Site & Intersection & $n$ & 0 h & +1 h & +2 h & +3 h \\
\midrule
Site 3 & Tianlin Road--Hongcao Road & 1 & 0.022 & 0.013 & 0.005 & \textbf{0.001} \\
Site 4 & Zhongshan West Road--Hongqiao Road & 3 & 0.083 & 0.049 & \textbf{0.021} & 0.077 \\
\midrule
Pooled & Sites 3--4 & 4 & 0.073 & 0.043 & \textbf{0.019} & 0.067 \\
\bottomrule
\end{tabularx}
\end{table}
\par The temporal-shift comparison indicates that part of the mismatch at Sites 3 and 4
was associated with timing offsets rather than solely with water-depth magnitude
errors. The best agreement occurred after a 3 h delay at Site 3 and a 2 h delay at
Site 4, reducing the pooled RMSE of these two sites from 0.073 m to 0.019 m under
the 2 h delayed comparison. This behaviour is consistent with uncertainty in the
station-based rainfall forcing, which may not fully capture the local timing and
spatial heterogeneity of rainfall at individual intersections. We therefore use
the original time-matched RMSEs as the primary validation results and treat the
shifted comparison only as a sensitivity analysis.

\subsection{Additional inundation simulation results}
\begin{figure}[H]
    \centering
    \includegraphics[width=\textwidth]{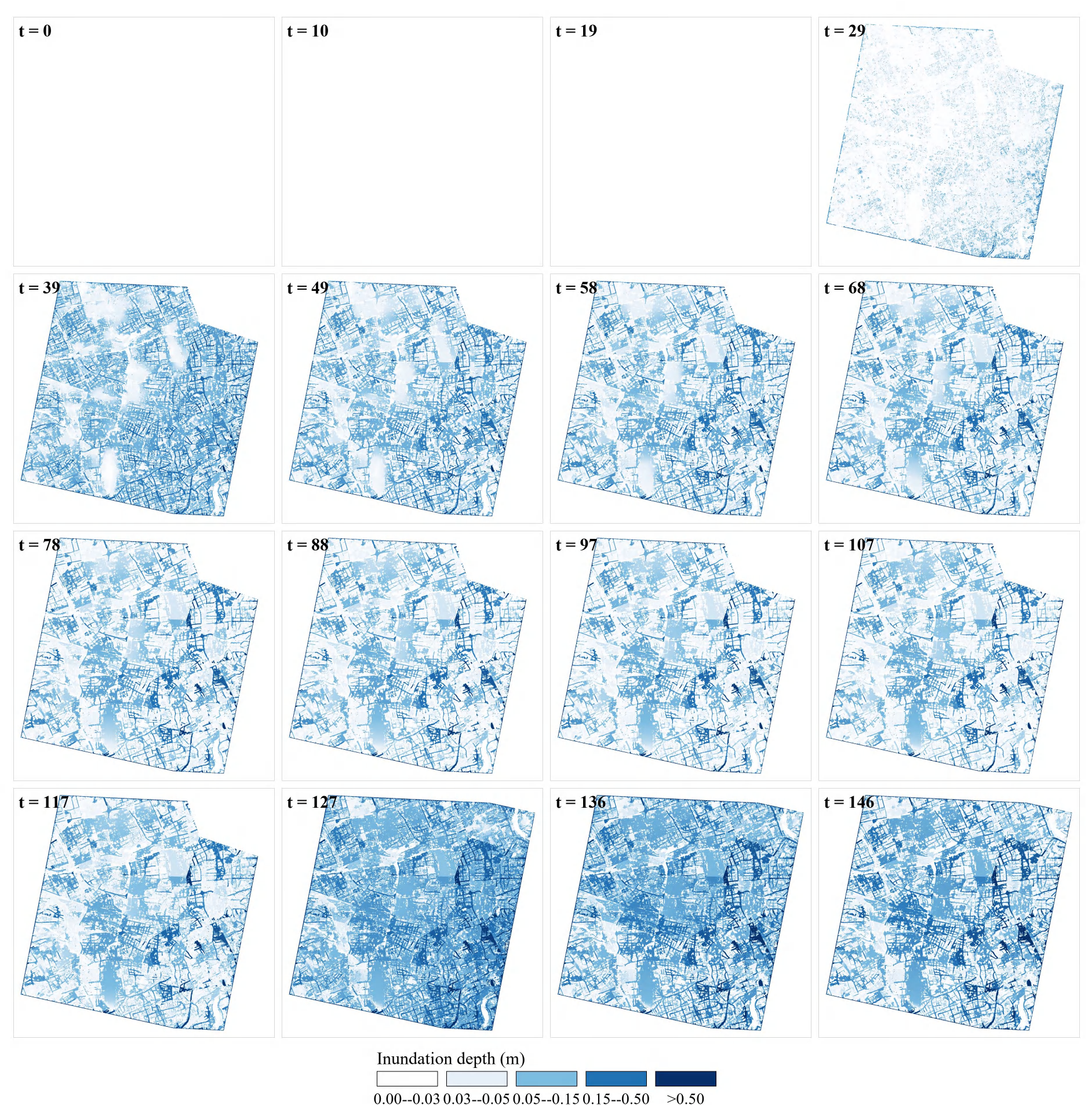}
    \caption{Representative temporal evolution of simulated inundation during the Bebinca--Pulasan event. Sixteen hourly snapshots were selected to illustrate the onset, expansion, peak, persistence, and recession stages of the simulated inundation process.}
    \label{fig:supp_bebinca_process}
\end{figure}

\begin{figure}[p]
    \centering
    \includegraphics[width=\textwidth]{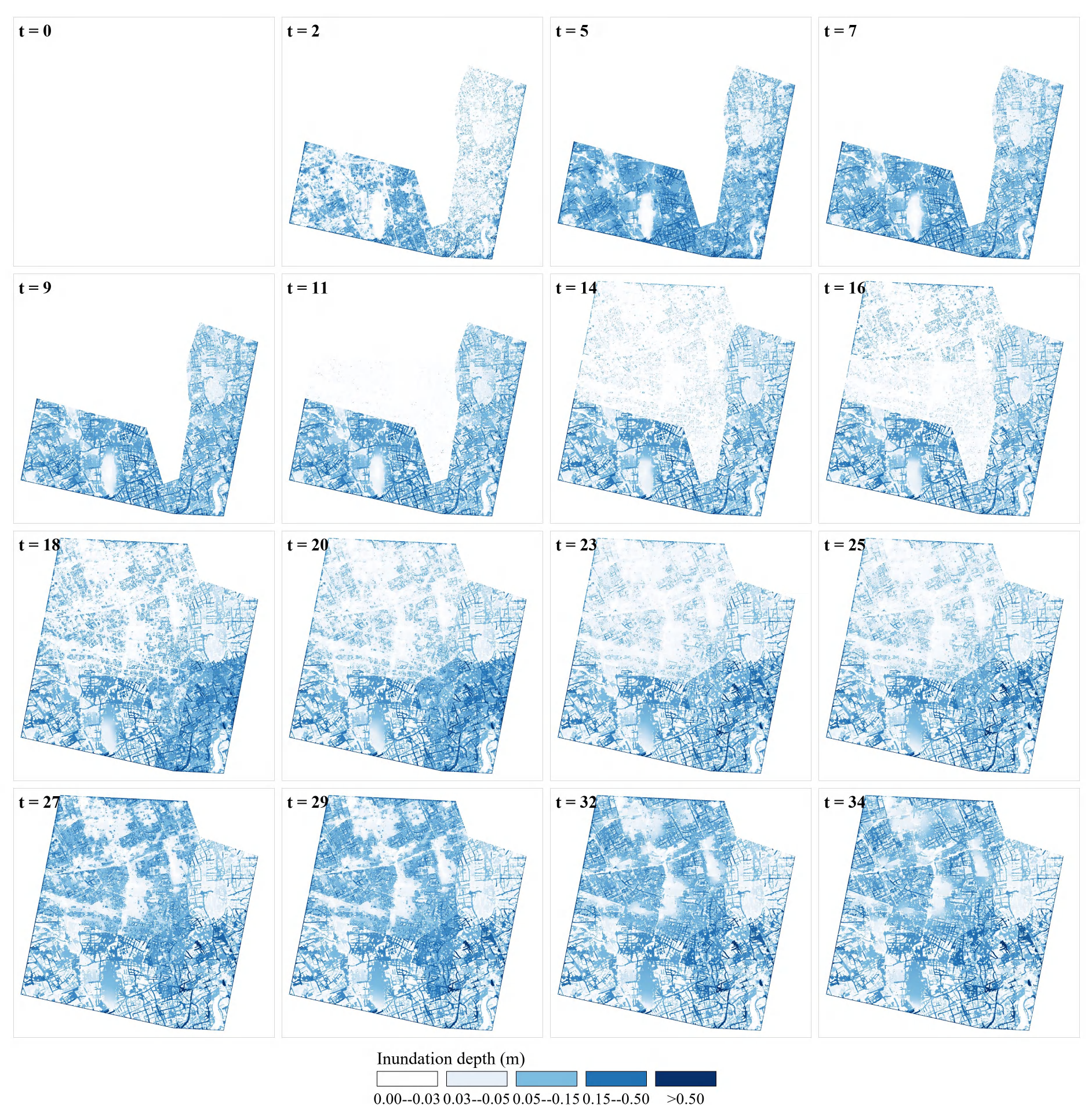}
    \caption{Representative temporal evolution of simulated inundation during Typhoon Goni. Sixteen hourly snapshots were selected to illustrate the onset, expansion, peak, persistence, and recession stages of the simulated inundation process.}
    \label{fig:supp_goni_process}
\end{figure}

\begin{figure}[p]
    \centering
    \includegraphics[width=\textwidth]{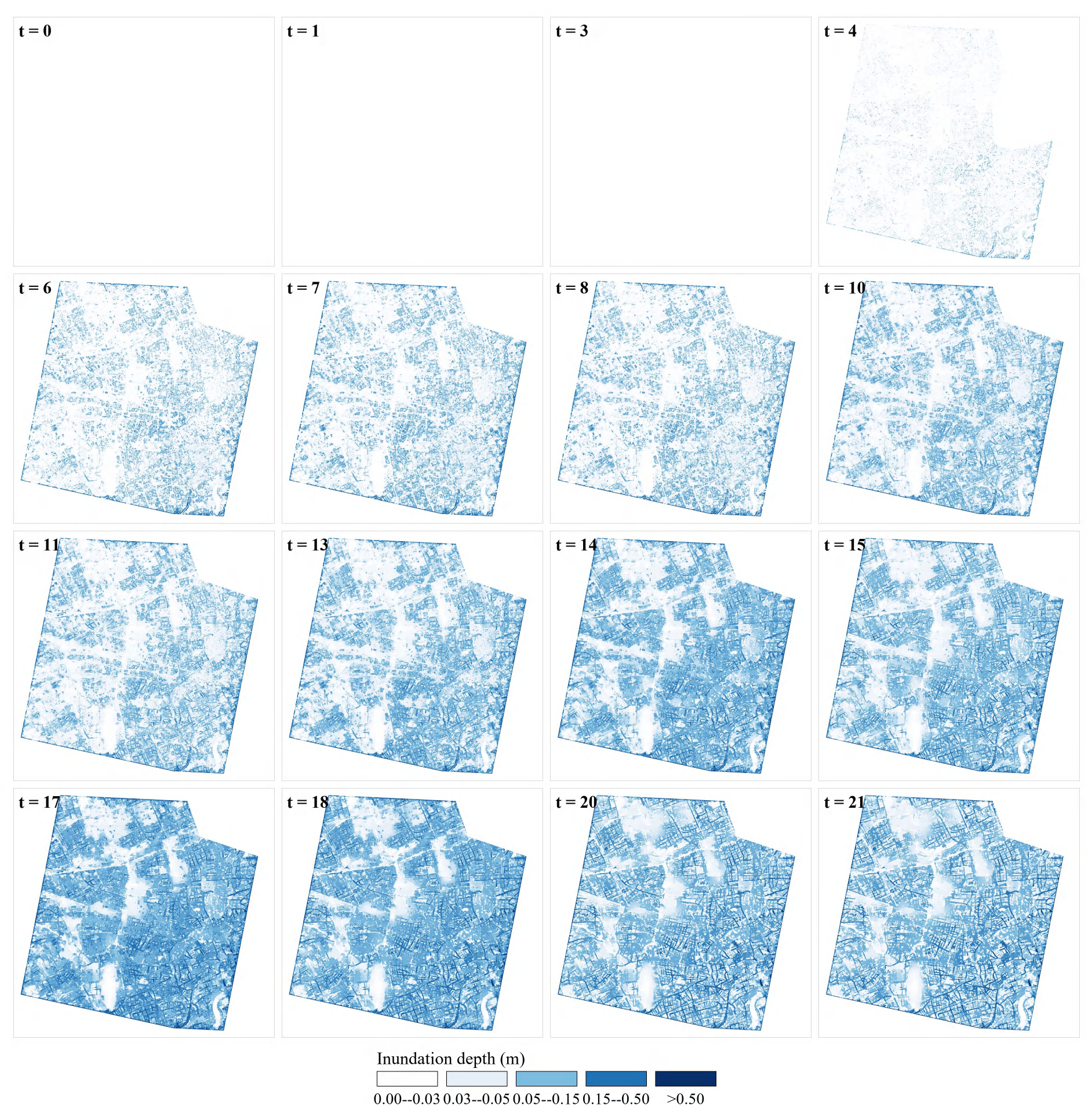}
    \caption{Representative temporal evolution of simulated inundation during Typhoon Hagupit. Sixteen hourly snapshots were selected to illustrate the onset, expansion, peak, persistence, and recession stages of the simulated inundation process.}
    \label{fig:supp_hagupit_process}
\end{figure}

\begin{figure}[p]
    \centering
    \includegraphics[width=\textwidth]{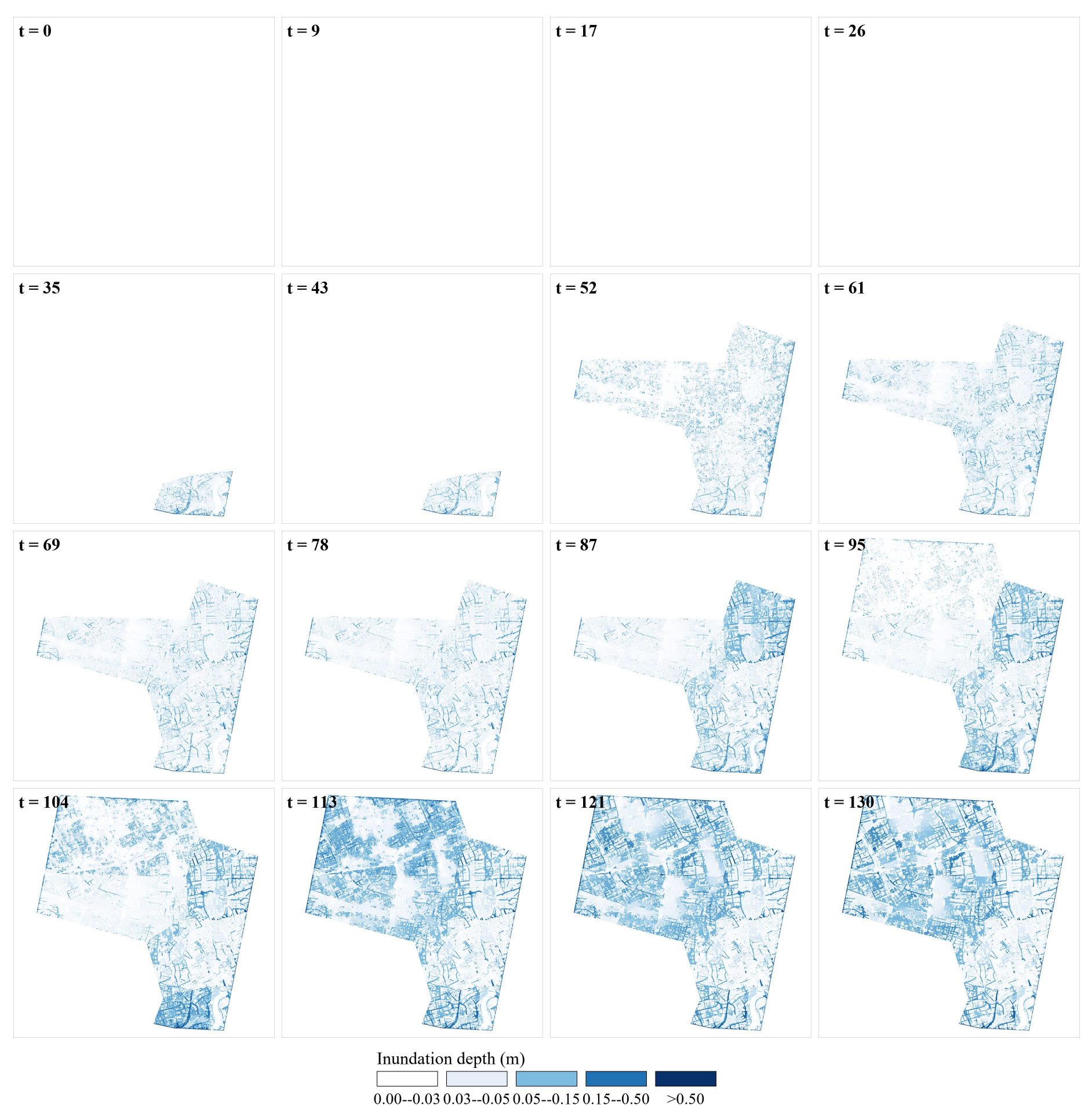}
    \caption{Representative temporal evolution of simulated inundation during Typhoon In-fa. Sixteen hourly snapshots were selected to illustrate the onset, expansion, peak, persistence, and recession stages of the simulated inundation process.}
    \label{fig:supp_infa_process}
\end{figure}

\begin{figure}[p]
    \centering
    \includegraphics[width=\textwidth]{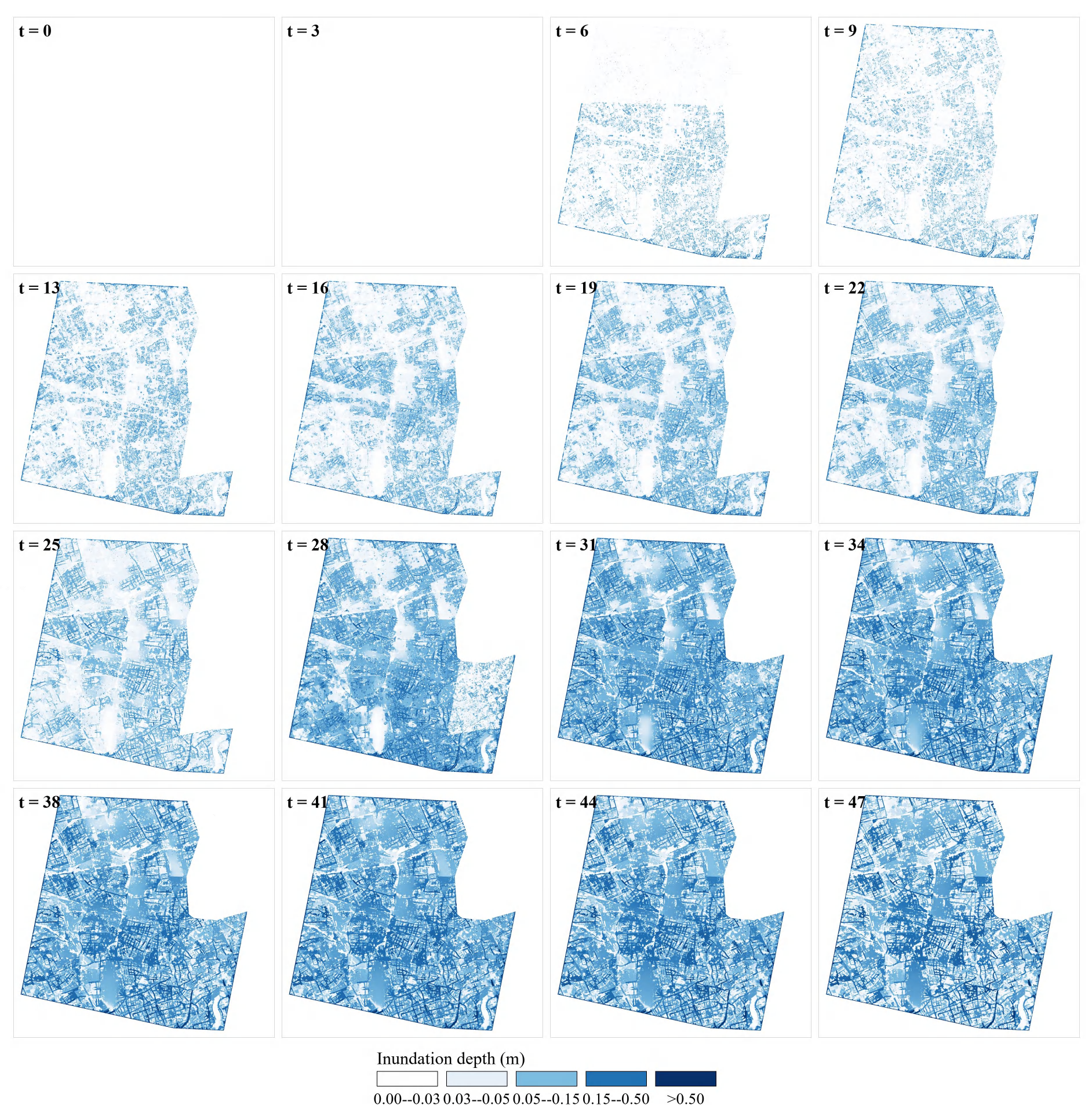}
    \caption{Representative temporal evolution of simulated inundation during Typhoon Lekima. Sixteen hourly snapshots were selected to illustrate the onset, expansion, peak, persistence, and recession stages of the simulated inundation process.}
    \label{fig:supp_lekima_process}
\end{figure}

\begin{figure}[p]
    \centering
    \includegraphics[width=\textwidth]{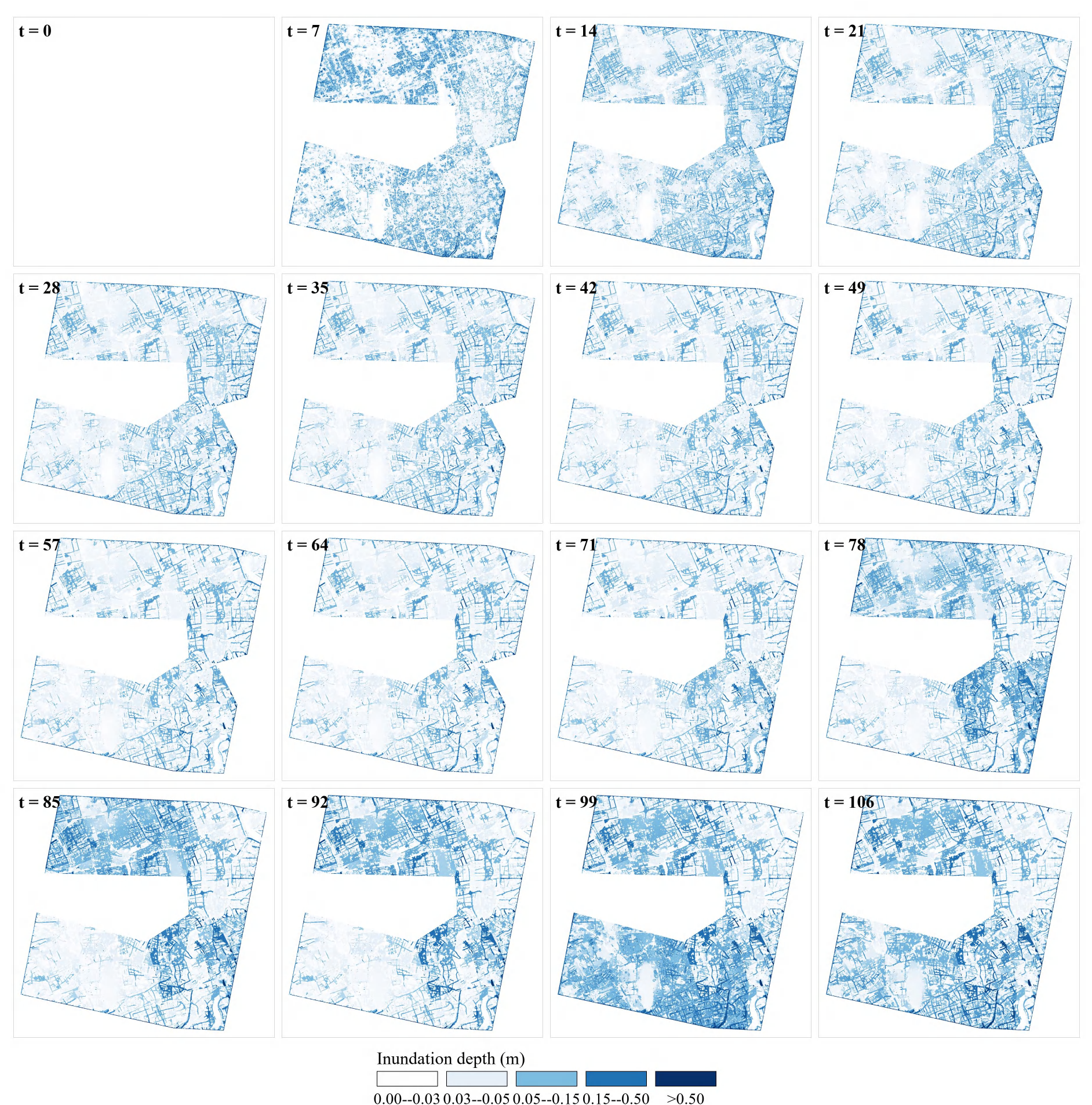}
    \caption{Representative temporal evolution of simulated inundation during Typhoon Lingling. Sixteen hourly snapshots were selected to illustrate the onset, expansion, peak, persistence, and recession stages of the simulated inundation process.}
    \label{fig:supp_lingling_process}
\end{figure}

\begin{figure}[p]
    \centering
    \includegraphics[width=\textwidth]{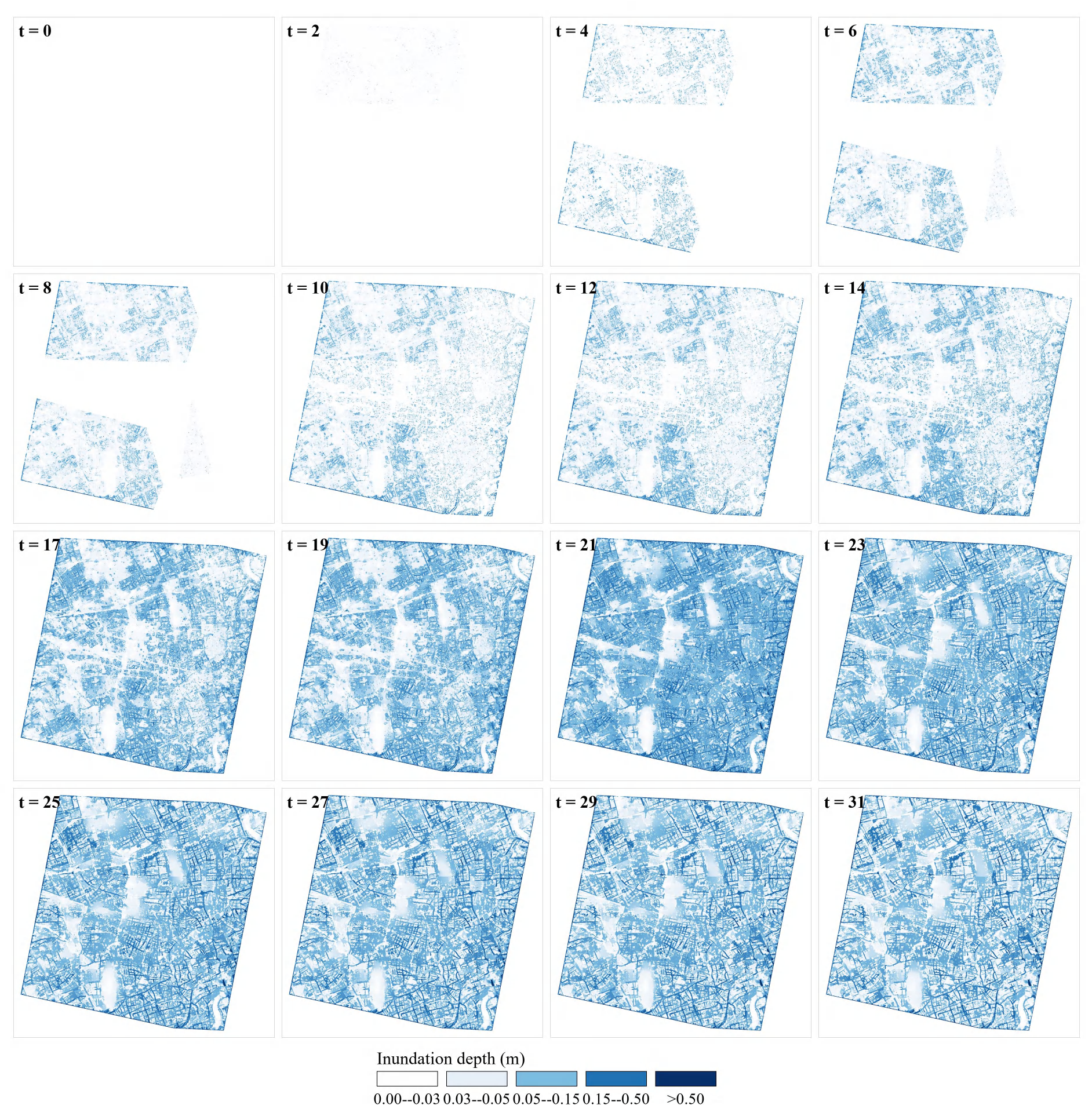}
    \caption{Representative temporal evolution of simulated inundation during Typhoon Mitag. Sixteen hourly snapshots were selected to illustrate the onset, expansion, peak, persistence, and recession stages of the simulated inundation process.}
    \label{fig:supp_mitag_process}
\end{figure}

\begin{figure}[p]
    \centering
    \includegraphics[width=\textwidth]{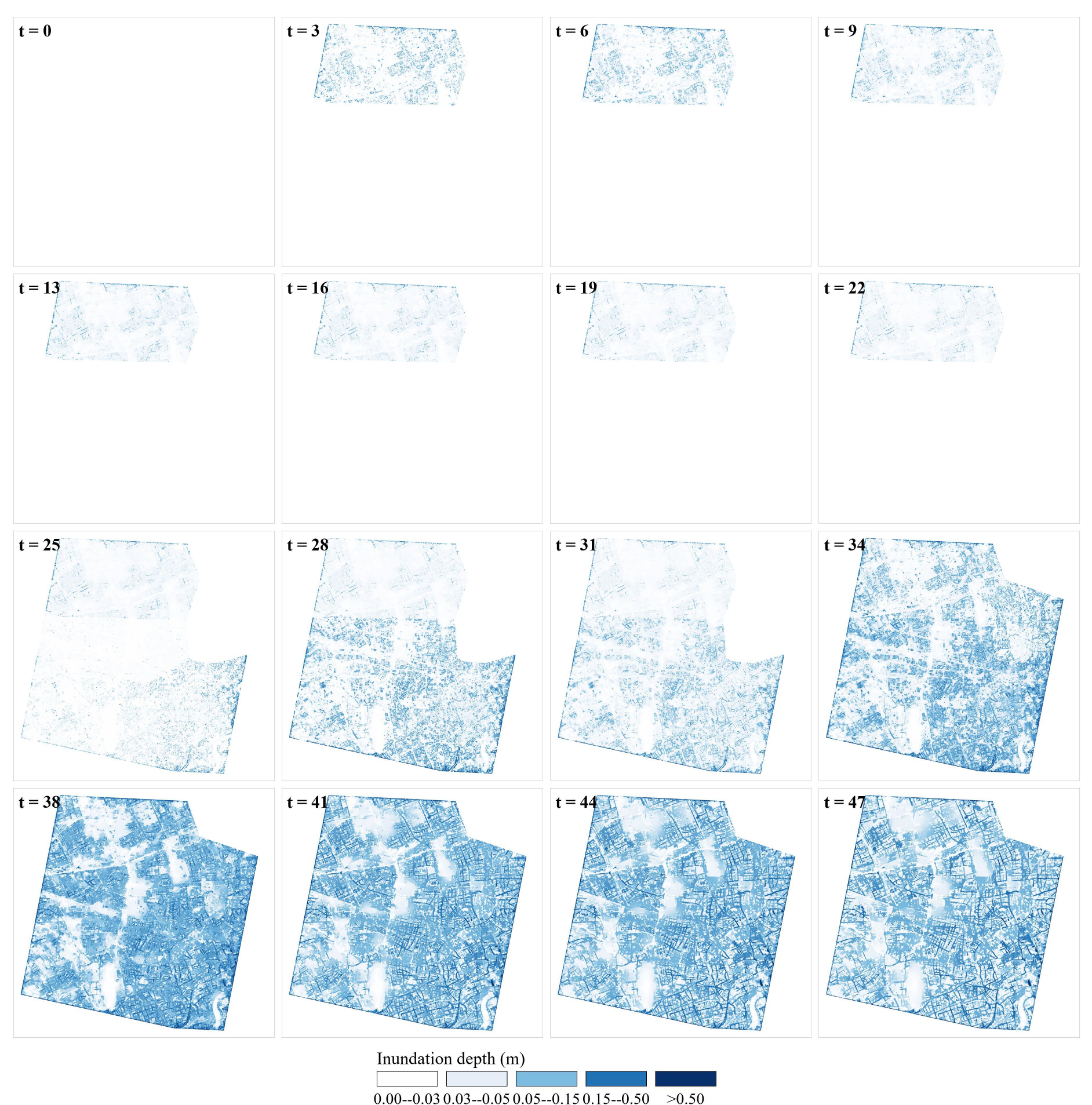}
    \caption{Representative temporal evolution of simulated inundation during Typhoon Muifa. Sixteen hourly snapshots were selected to illustrate the onset, expansion, peak, persistence, and recession stages of the simulated inundation process.}
    \label{fig:supp_muifa_process}
\end{figure}

\begin{figure}[p]
    \centering
    \includegraphics[width=\textwidth]{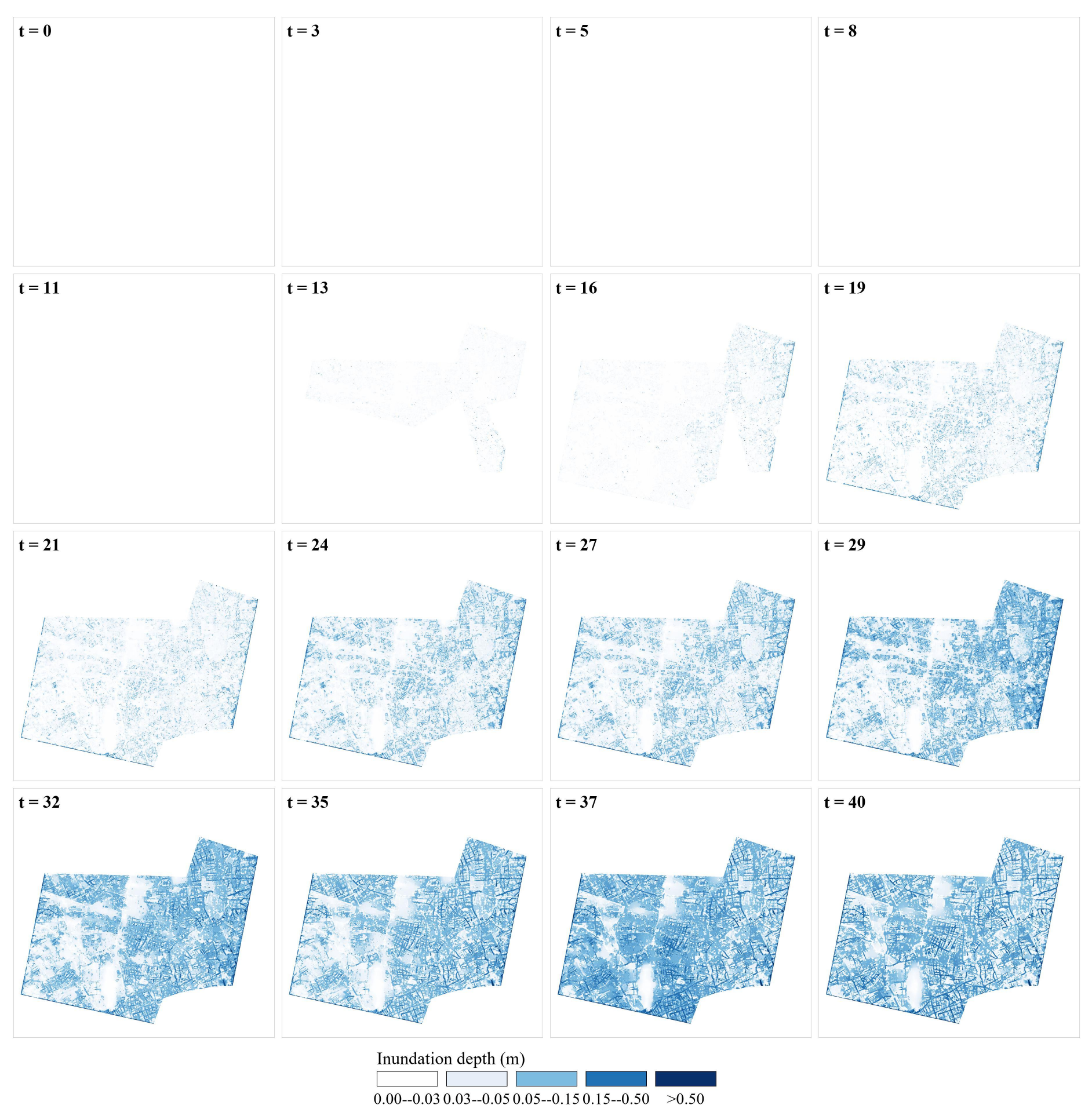}
    \caption{Representative temporal evolution of simulated inundation during Typhoon Rumbia. Sixteen hourly snapshots were selected to illustrate the onset, expansion, peak, persistence, and recession stages of the simulated inundation process.}
    \label{fig:supp_rumbia_process}
\end{figure}

\begin{figure}[p]
    \centering
    \includegraphics[width=\textwidth]{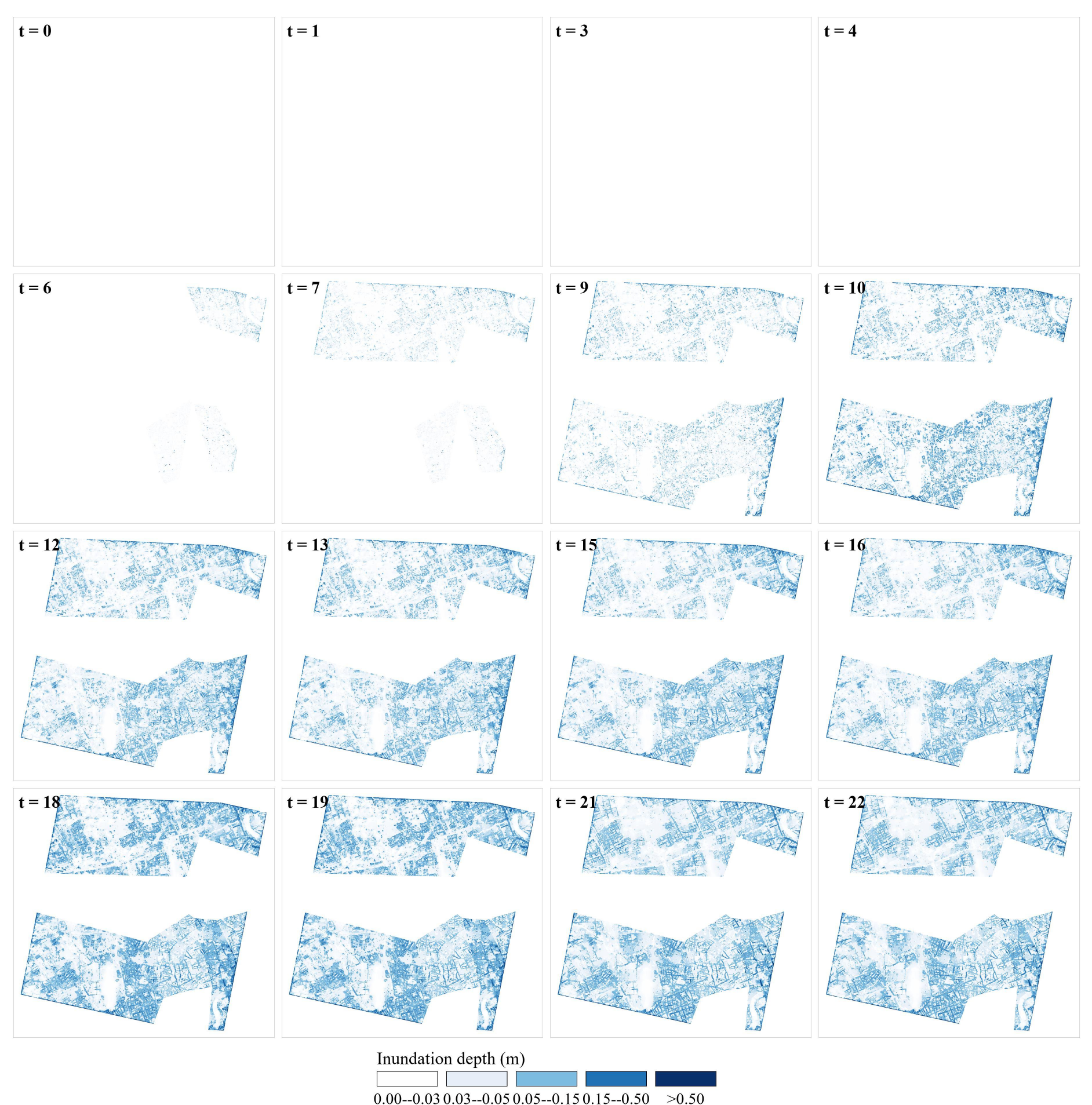}
    \caption{Representative temporal evolution of simulated inundation during Typhoon Yagi. Sixteen hourly snapshots were selected to illustrate the onset, expansion, peak, persistence, and recession stages of the simulated inundation process.}
    \label{fig:supp_yagi_process}
\end{figure}

\clearpage

\subsection{Additional inundation prediction results}

\begin{figure}[htbp]
    \centering
    \includegraphics[width=\textwidth]{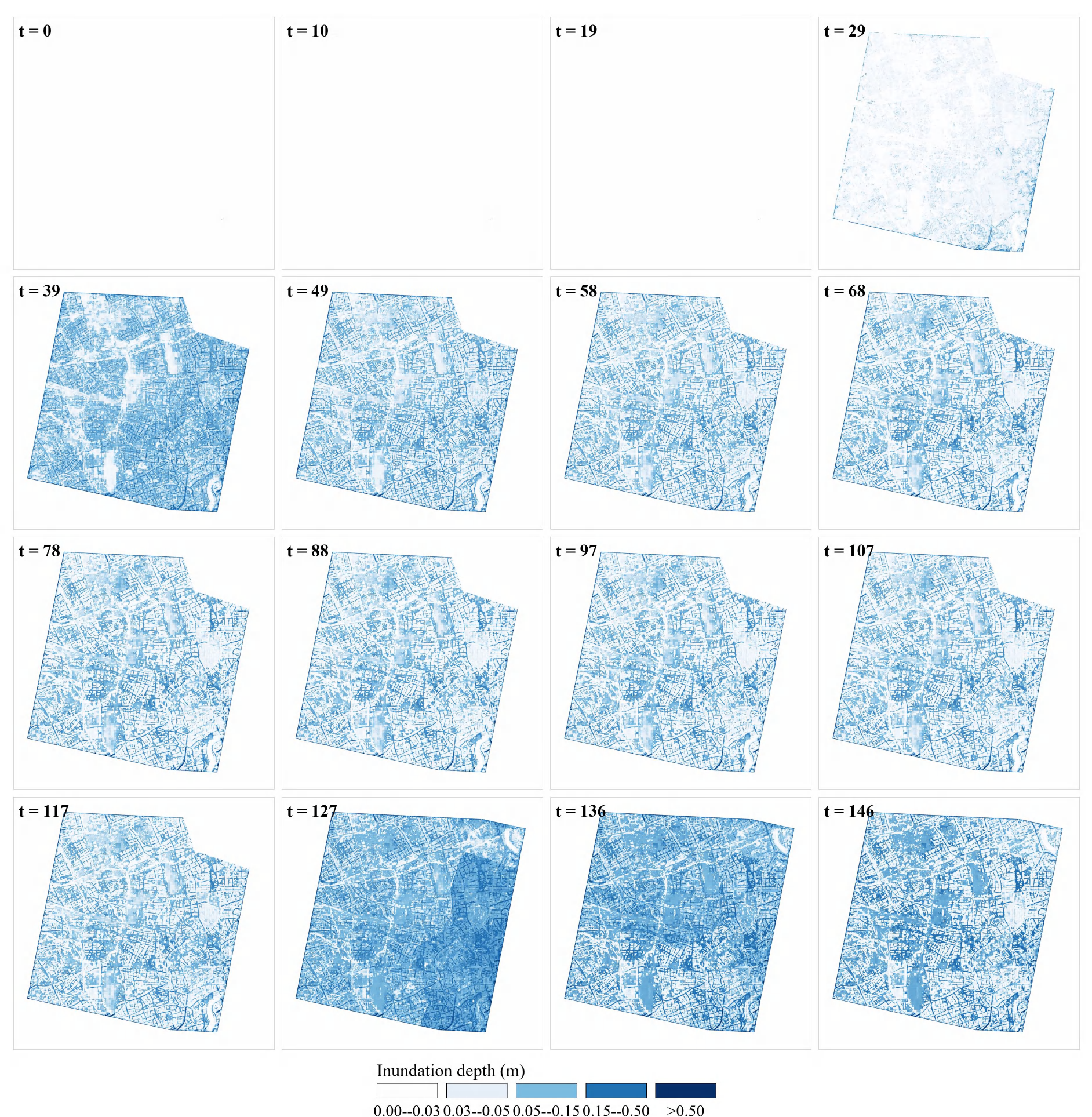}
    \caption{Representative temporal evolution of predicted inundation during the Bebinca--Pulasan compound event. Sixteen hourly snapshots were selected to illustrate the onset, expansion, peak, persistence, and recession stages of the predicted inundation process.}
    \label{fig:supp_bebinca_pred_process}
\end{figure}

\begin{figure}[p]
    \centering
    \includegraphics[width=\textwidth]{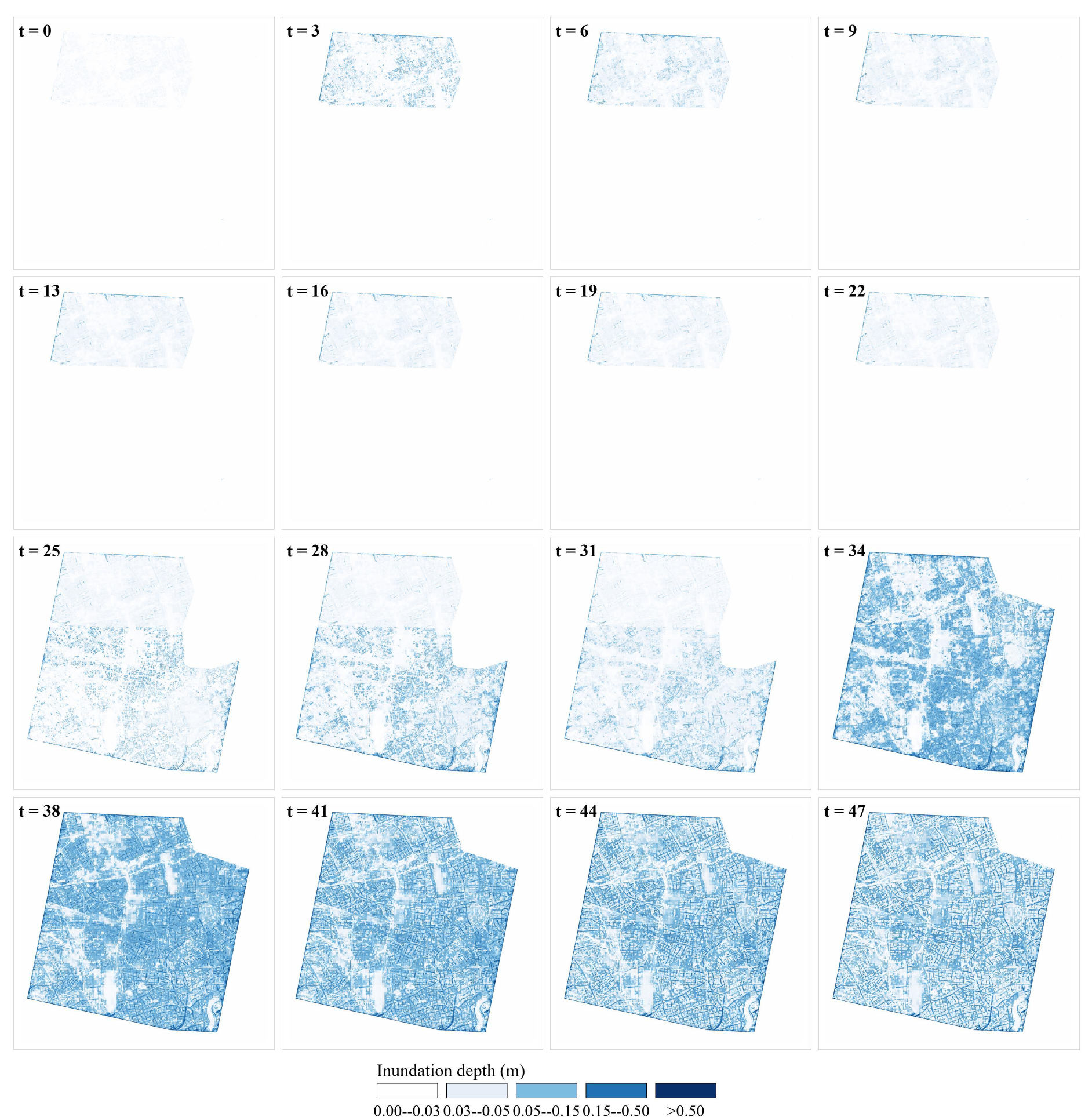}
    \caption{Representative temporal evolution of predicted inundation during Typhoon Muifa. Sixteen hourly snapshots were selected to illustrate the onset, expansion, peak, persistence, and recession stages of the predicted inundation process.}
    \label{fig:supp_muifa_pred_process}
\end{figure}

\begin{figure}[p]
    \centering
    \includegraphics[width=\textwidth]{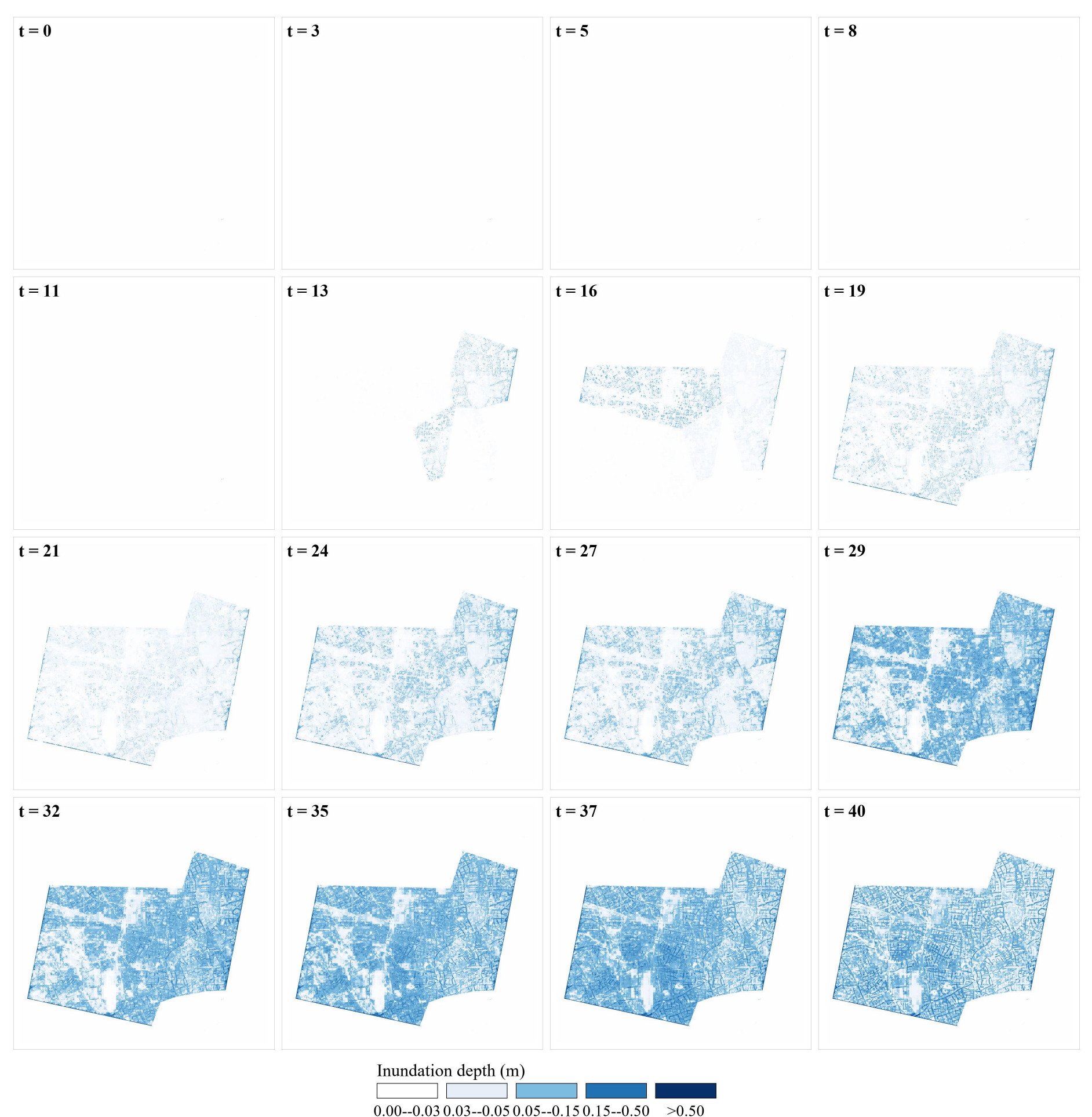}
    \caption{Representative temporal evolution of predicted inundation during Typhoon Rumbia. Sixteen hourly snapshots were selected to illustrate the onset, expansion, peak, persistence, and recession stages of the predicted inundation process.}
    \label{fig:supp_rumbia_pred_process}
\end{figure}

\section{Technical Notes and Figures on Methods}

\subsection{Summary of input datasets}
\begingroup
\footnotesize
\setlength{\tabcolsep}{3.5pt}
\renewcommand{\arraystretch}{1.12}

\begin{longtable}{
|>{\raggedright\arraybackslash}p{0.16\textwidth}
|>{\raggedright\arraybackslash}p{0.24\textwidth}
|>{\raggedright\arraybackslash}p{0.22\textwidth}
|>{\raggedright\arraybackslash}p{0.09\textwidth}
|>{\raggedright\arraybackslash}p{0.20\textwidth}|}
\caption{\textbf{Input datasets used in this study.} Content, source, format and quantity or number of observations of the data used in this study.}
\label{tab:input_datasets} \\
\hline
\textbf{Name} & \textbf{Content} & \textbf{Data Source} & \textbf{Format} & \textbf{Quantity} \\
\hline
\endfirsthead

\multicolumn{5}{l}{\footnotesize\textit{Table \thetable. continued}} \\
\hline
\textbf{Name} & \textbf{Content} & \textbf{Data Source} & \textbf{Format} & \textbf{Quantity} \\
\hline
\endhead

\hline
\multicolumn{5}{r}{\footnotesize\textit{Continued on next page}} \\
\endfoot

\hline
\endlastfoot

Stereo satellite imagery
& High-resolution forward- and backward-view stereo images and RPC data
& Shanghai Surveying and Mapping Institute
& TIFF, Text
& One 0.6 m \(\times\) 0.6 m forward-view image with 969,308,000 pixels and one 0.8 m \(\times\) 0.8 m backward-view image with 1,434,560,000 pixels, used to a DSM
at 1 m spatial resolution \\
\hline

Land-use data
& Land-use data of Shanghai
& Dynamic World
& TIFF
& 10 m \(\times\) 10 m, 89,338,320 raster cells \\
\hline

Rainfall data
& Hourly rainfall data for historical typhoon-related events in Shanghai
& Shanghai Meteorological Service
& Excel
& Hourly rainfall records at 11 meteorological stations for ten events: Bebinca--Pulasan, Goni, Hagupit, In-fa, Lekima, Lingling, Mitag, Muifa, Rumbia and Yagi \\
\hline

Meteorological station data
& Locations of meteorological stations
& Shanghai Meteorological Service
& SHP
& 11 locations within the study area \\
\hline

Observed inundation records
& Observed inundation depth data
& Shanghai Water Authority
& Excel
& 9 records at 4 observation locations \\
\hline

Building data
& Building boundaries and height attributes
& OpenStreetMap (OSM) and China Multi-Attribute Building Dataset (CMAB;\cite{Zhang2025CMAB}) 
& SHP
& 330,300 building records \\
\hline

Road data
& Road-boundary vector data
& OpenStreetMap (OSM)
& SHP
& 13,864 road records \\
\hline

Water-network data
& Hydrographic vector data, including waterway lines and water polygons
& OpenStreetMap (OSM)
& SHP
& 686 waterway line features and 389 water polygon features \\

\end{longtable}

\vspace{-0.6em}
\noindent\begin{minipage}{\textwidth}
\footnotesize
Note: Dynamic World land-use data were derived from \cite{Brown2022DynamicWorld}. 
Building data were compiled from OpenStreetMap (OSM) and the China Multi-Attribute Building Dataset (CMAB), and road and water-network vectors were obtained from OSM \cite{OpenStreetMap2025}. 
The Bebinca--Pulasan sequence was counted as one compound rainfall event. 
Reported quantities refer to the data used in this study after spatial clipping, preprocessing and quality control, except for the stereo satellite imagery, for which the original image dimensions are reported.
\end{minipage}

\endgroup

\subsection{Historical typhoon events}
\begin{table}[H]
\centering
\caption{Historical typhoon-related rainfall events used in this study.}
\label{tab:typhoon_events}
\footnotesize
\renewcommand{\arraystretch}{1.15}
\begin{tabularx}{\linewidth}{
|>{\raggedright\arraybackslash}p{0.22\linewidth}
|>{\raggedright\arraybackslash}p{0.24\linewidth}
|>{\raggedright\arraybackslash}p{0.24\linewidth}
|>{\raggedright\arraybackslash}X|}
\hline
\textbf{Event} & \textbf{Start time} & \textbf{End time} & \textbf{Hourly records} \\
\hline
Goni & 2015-08-23 06:00 & 2015-08-24 17:00 & 36 \\
\hline
Yagi & 2018-08-12 02:00 & 2018-08-13 01:00 & 24 \\
\hline
Rumbia & 2018-08-16 02:00 & 2018-08-17 19:00 & 42 \\
\hline
Lekima & 2019-08-09 11:00 & 2019-08-11 11:00 & 49 \\
\hline
Lingling & 2019-09-02 08:00 & 2019-09-06 19:00 & 108 \\
\hline
Mitag & 2019-10-01 04:00 & 2019-10-02 12:00 & 33 \\
\hline
Hagupit & 2020-08-04 16:00 & 2020-08-05 14:00 & 23 \\
\hline
In-fa & 2021-07-23 02:00 & 2021-07-28 11:00 & 130 \\
\hline
Muifa & 2022-09-13 13:00 & 2022-09-15 12:00 & 48 \\
\hline
Bebinca--Pulasan & 2024-09-15 03:00 & 2024-09-21 06:00 & 148 \\
\hline
\end{tabularx}

\vspace{0.4em}
\begin{minipage}{\linewidth}
\footnotesize
Note: Start and end times define the hourly rainfall-forcing windows used in the hydrodynamic simulations and surrogate-model experiments. The Bebinca--Pulasan sequence was treated as one compound rainfall event because the rainfall forcing and inundation response were temporally connected. Hourly records were counted inclusively from the start to the end timestamp.
\end{minipage}
\end{table}
\subsection{Hydraulic terrain conditioning}
\par
\begin{figure}[H]
    \centering
    \includegraphics[width=0.75\linewidth]{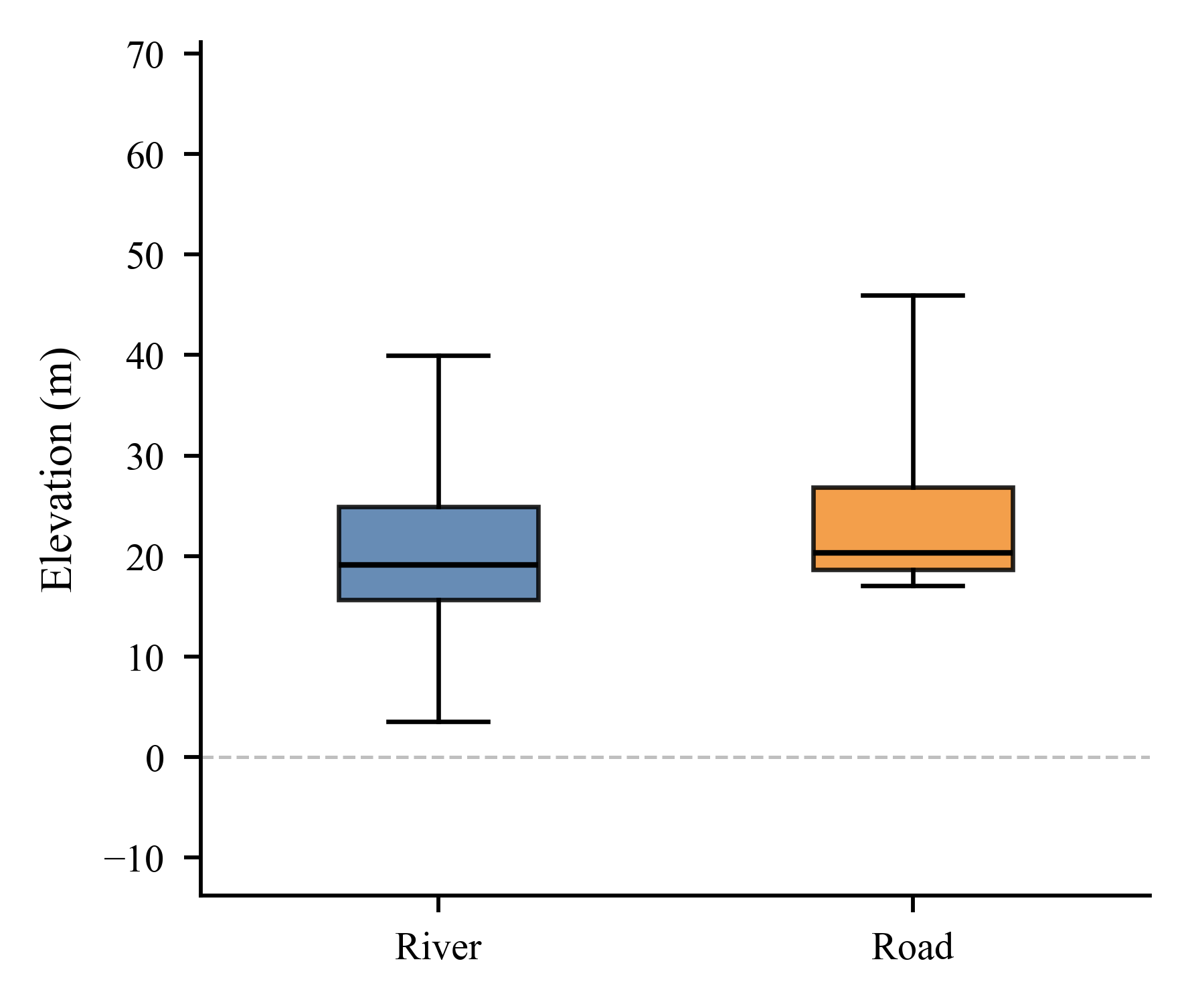}
    \caption{
    Raw DSM elevation distributions within river and road masks before hydraulic conditioning.
    Boxes represent the interquartile range, center lines indicate the median, and whiskers denote the 5th--95th percentiles.
    The full elevation ranges are $-134.0$ to $211.8$ m for river pixels and $-103.8$ to $174.6$ m for road pixels.
    }
    \label{fig:dsm_boxplot_comparison}
\end{figure}

 Raw DSM elevations within the river and road masks were first examined to guide the hydraulic terrain-conditioning strategy. As shown in Fig.~\ref{fig:dsm_boxplot_comparison}, both masks exhibited pronounced noise tails and physically unrealistic elevation values. These artefacts were associated with water-surface reflection, low texture, bridges, elevated roads and stereo-matching errors. Therefore, robust object-based conditioning was applied instead of direct averaging or unfiltered smoothing. River corridors were flattened using median elevations to suppress bidirectional outliers. For road pixels, physically unrealistic negative elevations were first replaced by the mean ground elevation of Shanghai. Long road features were then processed as local segments, and the segment-level lower-envelope elevation was used to
represent hydraulically effective ground-level road corridors. This procedure
reduced artefacts from vehicles, vegetation, stereo noise and elevated structures,
while avoiding excessive smoothing across heterogeneous road segments.The vertical axis is truncated for readability; full elevation ranges are reported in the caption.

\subsection{Construction of spatial parameter fields}
\par Spatial parameter fields were constructed by assigning land-cover-specific
hydraulic and loss parameters to the modelling grid. The land-cover map was first
harmonized with the hydrodynamic grid, after which each grid cell was assigned a
Manning's roughness coefficient, impervious fraction, maximum deficit, initial
deficit and constant loss rate according to its dominant land-cover class
(Table S5). These values were used as class-level effective parameters rather
than pixel-wise calibrated quantities, thereby limiting calibration freedom while
retaining physically interpretable spatial heterogeneity.
\begin{table}[htbp]
\centering
\caption{\textbf{Land-cover-based hydraulic and infiltration parameters used in the rain-on-grid hydrodynamic model.}
Surface hydraulic parameters include Manning's roughness coefficient and imperviousness. Infiltration parameters follow the Deficit and Constant method.}
\label{tab:infiltration_parameters}

\small
\setlength{\tabcolsep}{5pt}
\renewcommand{\arraystretch}{1.18}

\begin{threeparttable}
\begin{tabular*}{0.95\textwidth}{@{\extracolsep{\fill}}clccccc@{}}
\toprule
\multirow{2}{*}{\textbf{ID}} &
\multirow{2}{*}{\textbf{Land-cover class}} &
\multicolumn{2}{c}{\textbf{Surface parameters}} &
\multicolumn{3}{c}{\textbf{Infiltration parameters}} \\
\cmidrule(lr){3-4} \cmidrule(lr){5-7}
&
&
\makecell{\textbf{Manning's}\\ \textbf{$n$}} &
\makecell{\textbf{Imperv.}\\ \textbf{(\%)}} &
\makecell{\textbf{Max.}\\ \textbf{deficit}\\ \textbf{(mm)}} &
\makecell{\textbf{Initial}\\ \textbf{deficit}\\ \textbf{(mm)}} &
\makecell{\textbf{Percolation}\\ \textbf{rate}\\ \textbf{(mm h$^{-1}$)}} \\
\midrule
1  & Trees              & 0.080 & 1   & 158 & 79 & 50 \\
2  & Grass              & 0.040 & 2   & 95  & 48 & 50 \\
3  & Flooded vegetation & 0.100 & 0   & 158 & 79 & 50 \\
4  & Crops              & 0.035 & 1   & 95  & 48 & 50 \\
5  & Shrub and scrub    & 0.060 & 2   & 95  & 48 & 50 \\
6  & Roads              & 0.055 & 22  & 0   & 0  & 80 \\
7  & Bare ground        & 0.030 & 2   & 95  & 48 & 50 \\
8  & Snow and ice       & 0.010 & 0   & 0   & 0  & 50 \\
9  & Buildings          & 0.010 & 100 & 0   & 0  & 0  \\
10 & Water              & 0.030 & 0   & 0   & 0  & 40 \\
\bottomrule
\end{tabular*}

\begin{tablenotes}[flushleft]
\small
\item \textbf{Note:} NoData cells were excluded from hydrodynamic calculation and model evaluation.
Imperv. denotes imperviousness, defined as the percentage of each land-cover class treated as impervious.
Maximum deficit, initial deficit and percolation rate are parameters of the Deficit and Constant infiltration method.
\end{tablenotes}
\end{threeparttable}

\end{table}

\addcontentsline{toc}{section}{References}

\clearpage
\bibliographystyle{unsrtnat}
\bibliography{SI_references}